%% file: article.tex
\documentclass[aps,pra,reprint,superscriptaddress,nofootinbib,amsmath,amssymb,longbibliography]{revtex4-2}
\usepackage[T1]{fontenc}
\usepackage{ragged2e}
\usepackage{lmodern,graphicx,microtype}
\usepackage[colorlinks=true,allcolors=black]{hyperref}
\begin{document}
\pdfpagewidth=9.25in
\pdfpageheight=12in
\hoffset=25bp
\voffset=50bp
\title{Logarithmic-depth quantum circuits for symmetric functions on a tree}
\input{byline.tex}
\begin{abstract}
With all-to-all connectivity, unitary circuits can evaluate any symmetric Boolean function exactly in logarithmic depth. On a nearest-neighbor chain or square grid, propagation delays rule out this depth for every nonconstant function. This paper shows that a perfect binary tree retains logarithmic depth with two-qubit gates confined to edges. For \(n\) inputs, the Fourier construction achieves depth \(O(\log n)\) and size \(O(n)\) with \(m=\lceil\log_2(n+1)\rceil\) clean ancillas and exact controlled phases. It borrows additional qubits within total width \(O(n)\). Local counters add group weights to borrowed registers. Fourier conjugation turns the inverse of a broadcast addition into a tree sum that recovers the total weight from the changes in these registers. Including routing and uncomputation, the circuit attains asymptotically optimal depth and size for every nonconstant function. With Clifford+$T$ alone, the segmented sum retains linear size and the same clean space at depth \(O(\log n\log\log n)\). The block method achieves logarithmic depth and linear size with more clean ancillas.
\end{abstract}
\maketitle\raggedbottom
\section{Introduction}
A symmetric Boolean function depends only on the Hamming weight \(k\) of its input. A group of inputs can therefore be replaced by a count of its ones when evaluating the function. For a nonconstant function, however, every input can affect the output. The depth of a quantum oracle thus depends on how quickly information from every input can reach the target.

One approach to circuit synthesis maps Reed--Muller lattices directly to the available layout~\cite{r1}. A second approach computes the weight and then borrows the input qubits to look up the function value~\cite{r2}. This value determines whether to flip the target, whose initial state is arbitrary. Reversing the count erases the weight coherently. Unitary circuits for this oracle achieve logarithmic depth with all-to-all connectivity and square-root depth on a two-dimensional nearest-neighbor grid~\cite{r3}.

At logarithmic depth the lookup can account for much of the clean workspace. The block counter in Ref.~\cite{r3} uses \(O(n\sqrt{\log n}/2^{\sqrt{\log n}})\) clean qubits in addition to the output. For the complete oracle, including the lookup, the reported bound is \(O(n/\log n)\).

Zi et al.~\cite{r4} achieve logarithmic depth for the complete oracle with just enough clean space to store the weight. For \(n\) inputs this takes one register of \(m=\lceil\log_2(n+1)\rceil\) qubits. Their circuit has depth \(O(\log n)\) and size \(O(n\log n)\) with arbitrary one-qubit gates and CNOTs between any pair. It pipelines the count on a tree of \(m\)-qubit registers. The lookup takes only \(O(n)\) gates, so the extra logarithmic factor in the size bound comes from counting.

By borrowing only input qubits, Ref.~\cite{r4} attains minimum width \(n+m\) for counting with a separate output and width at most \(n+m+1\) for the oracle, including the target.

Workspace bounds also depend on whether the circuit may modify the inputs. For symmetric Boolean functions with polynomial-size uniform classical circuits, Takahashi and Tani~\cite{r5} obtain depth \(O(\log^2 n)\) with logarithmically many initialized and polynomially many uninitialized ancillary qubits. They use the inputs only as controls. Maslov et al.~\cite{r6} use \(O(n^2)\) gates with read-only input and a single writable qubit.

The gate set determines how quickly a circuit can distribute information. With unbounded fan-out, H{\o}yer and {\v S}palek~\cite{r7} give constant-depth approximations to counting, and Takahashi and Tani~\cite{r8} give exact constant-depth threshold circuits. Under \(\mathsf{QAC}^0\) reductions, Xu and Li~\cite{r9} show that computing a symmetric Boolean function is equivalent to implementing fan-out of size equal to its transition radius, a parameter determined by the weights at which the function changes value.

When two-qubit gates act only along edges, information travels at most one edge per layer. In a unitary circuit of depth \(d\), only inputs within \(d\) edges can affect the target. For every nonconstant symmetric function this gives depth lower bounds of \(\Omega(n)\) on a chain and \(\Omega(\sqrt n)\) on a square grid. A perfect binary tree brings all inputs within logarithmic distance of the root. Each subtree can summarize its inputs by a single count, but all bits of that count must pass through the same edge. Waiting for a complete count at each level can make the depth quadratic in the height.

\begin{table*}[t]\caption{Upper bounds for the complete Boolean oracle, including evaluation, routing and uncomputation. All circuits are unitary. Total width counts each qubit once, including borrowed qubits. The target may start in any state and does not count as a clean ancilla. A dash denotes an unquoted bound. An exact controlled phase costs a constant number of arbitrary one-qubit gates and edge CNOTs. Each tree circuit has its own layout. The last four rows correspond to Fourier summation (Sec.~IV~D), segmented addition (Sec.~IV~B), the block method (Sec.~III~B) and the pipeline (Sec.~III~A).}\label{tab:bounds}\begin{ruledtabular}\footnotesize\setlength{\tabcolsep}{3pt}\begin{tabular}{lllllll}
 Construction  &  Topology  &  Gates allowed  &  Size  &  Depth  &  Clean ancillas  &  Total width \\\hline
 Ref.~\cite{r2}  &  All-to-all  &  Any 1-qubit + CNOT  &  \textemdash{}  &  \(O(\log^2 n)\)  &  \(\lceil\log_2(n+1)\rceil\)  &  \textemdash{} \\
 Ref.~\cite{r3}  &  All-to-all  &  Any 1- and 2-qubit  &  \textemdash{}  &  \(O(\log n)\)  &  \(O(n/\log n)\)  &  \textemdash{} \\
 Ref.~\cite{r3}  &  2D grid  &  Any 1- and 2-qubit  &  \textemdash{}  &  \(O(\sqrt n)\)  &  \(O(\log^2 n)\)  &  \textemdash{} \\
 Ref.~\cite{r4}  &  All-to-all  &  Any 1-qubit + CNOT  &  \(O(n\log n)\)  &  \(O(\log n)\)  &  \(\lceil\log_2(n+1)\rceil\)  &  \(n+m+1\) \\
 Fourier sum  &  Perfect binary tree  &  Clifford+$T$ + exact phases  &  \(O(n)\)  &  \(O(\log n)\)  &  \(\lceil\log_2(n+1)\rceil\)  &  \(O(n)\) \\
 Segmented sum  &  Perfect binary tree  &  Clifford+$T$  &  \(O(n)\)  &  \(O(\log n\log\log n)\)  &  \(\lceil\log_2(n+1)\rceil\)  &  \(O(n)\) \\
 Block method  &  Perfect binary tree  &  Clifford+$T$  &  \(O(n)\)  &  \(O(\log n)\)  &  \(O(n\sqrt{\log n}/2^{\sqrt{\log n}})\)  &  \(O(n)\) \\
 Pipeline  &  Perfect binary tree  &  Clifford+$T$  &  \(O(n)\)  &  \(O(\log n)\)  &  \(O(n)\)  &  \(O(n)\) \\
\end{tabular}\end{ruledtabular}\end{table*}
The register tree in Ref.~\cite{r4} describes how to combine counts under all-to-all connectivity. Placing one qubit at each vertex of a physical tree also requires scheduling the movement of individual bits. In the phase circuit of that work, each of the \(s\) inputs in a block interacts with every bit of a borrowed word, giving \(sm\) pairings per block and \(nm\) in total, regardless of the partition.

This paper gives tree circuits of size \(O(n)\) for the complete oracle, improving on the \(O(n\log n)\) bound of Ref.~\cite{r4} even after routing and uncomputation are included. With exact controlled phases, logarithmic depth and \(m\) clean ancillas suffice simultaneously. For every nonconstant function, both depth and size are then optimal up to constant factors. The circuits borrow additional qubits outside the input register and restore them. Total width remains linear, with no claim of minimum width.

{\clubpenalty=10000 A bit-serial pipeline achieves logarithmic depth with Clifford+$T$ gates alone. A parent starts adding the low bits while its children are still computing the high bits. Each station must retain its operands to undo the addition. Counting within blocks first reduces the number of stations that need this storage. The resulting block method fits the entire oracle, including lookup, within the clean space bound quoted above for block counting alone. For balanced blocks this bound is asymptotically optimal among circuits that make all exact block weights available simultaneously.\par}
To use only one clean register, the local counters add each group's weight to a borrowed word. Subtracting the sum of the original words from the sum of the updated words leaves the total weight, even though no individual word need reveal a group weight. With Clifford+$T$ gates, segmented addition overlaps communication with carry propagation but incurs an extra depth factor of \(O(\log\log n)\) from recursive corrections. Fourier conjugation avoids this factor by turning the inverse of a broadcast addition into a sum at the root. In the broadcast, the root sends one word to all leaves, which add it to their own words in parallel.

The Fourier circuit keeps the gate count linear by doing most of the arithmetic within each group. The local counter recurses only on the low bits of the borrowed word, so the high bits need a single carry correction. For a group of capacity \(\Theta(m^4)\), this takes \(O(m^4)\) gates in \(O(m)\) layers. Only \(\Theta(n/m^4)\) words then participate in the tree sum. The arithmetic and routing per word can therefore cost as many gates as the local count while the total size remains linear.

\section{Tree model and resource bounds}
\subsection{Counting, evaluation and the Boolean oracle}
Let \(X\) hold \(x\in\{0,1\}^n\) of Hamming weight \(w=|x|\). A symmetric Boolean function has the form \(f(x)=g(w)\), where \(g:\{0,\ldots,n\}\to\{0,1\}\) is fixed at circuit synthesis. Our goal is to implement the following operation for either initial value \(t\) of the target qubit \(T\).

\begin{equation}U_f:\ |x\rangle_X|t\rangle_T\longmapsto |x\rangle_X|t\oplus g(w)\rangle_T.\end{equation}
The intermediate counting task of Refs.~\cite{r3} and~\cite{r4} uses an output register \(W\) of \(m\) qubits, where \(m=\lceil\log_2(n+1)\rceil\). We specify only \(|x\rangle_X|0^m\rangle_W\mapsto |x\rangle_X|w\rangle_W\). Counting alone retains \(W\) as its output. The complete oracle instead uses the weight as the argument of \(g\), updates \(t\) to \(t\oplus g(w)\) and reverses the count.

The circuit encodes the values of \(g\) in its gates. This requires no table register, but both the gates encoding the entries and those routing the address contribute to the size.

By linearity these maps fix the action on superpositions, including the relative phases of the input amplitudes. In particular, two weights that give the same function value must leave no distinguishable record in the workspace. The input and target may become entangled, but every temporary register must return to its initial state. Projection onto a subspace of fixed weight~\cite{r10} would instead select a particular weight.

Clean ancillas start and end in \(|0\rangle\). The \(m\) initialized qubits of \(W\) count as output for counting alone and as clean ancillas for Boolean evaluation. Borrowed qubits may start in arbitrary states. Each borrowing subroutine must restore them, including any entanglement with a reference. This also applies to borrowed inputs.

All logarithms are binary. An \(m\)-bit word represents \(z=\sum_{j=0}^{m-1}2^j z_j\) modulo \(N=2^m\). Bit zero is the least significant bit. In an operator product the rightmost factor acts first. Gate lists and arrows give the order of execution.

\subsection{Tree model and circuit resources}
Each vertex of the \textbf{physical tree} holds one qubit. The tree is a perfect binary tree of height \(L_{\mathrm{phys}}\) measured in edges, and two-qubit gates act only on adjacent vertices. For each input length we choose the register locations together with the circuit and return the registers to those locations. Our bounds need not hold for externally prescribed placements.

Put \(L=\lceil\log_2 n\rceil\). For the block method and both single-register circuits, an \textbf{index tree} of height \(L\) specifies the input groups and the regions for routing. Appending seven tag bits to an index path allocates distinct physical locations to different roles, giving \(L_{\mathrm{phys}}=L+7\). Appendix~G shows how to extend tracks into the bottom groups without long jumps. The pipeline with one input per leaf uses \(L+5\) directly.

A \textbf{station tree} connects stations that pass data between parent and child. In Sec.~III each leaf supplies an input bit or a block weight for counting. Internal stations add from the least significant bit up, retaining the history needed for reversal. They can send bits before a complete word arrives. Station height counts edges down to a leaf. The distance between registers depends on their physical placement.

Each station has designated qubits for its operands, outputs and any history needed for reversal. In the \textbf{logical dependency graph} of an update, each vertex denotes one qubit. An arrow from an operand to a target means that the target update depends on that operand. Two outputs can share both inputs, so the graph need not be a tree even for a single addition. An arrow specifies neither a physical edge nor a time slot. Gates sharing a qubit require distinct layers.

A temporary route must return displaced data, and the final register locations must agree with the specified map. In Sec.~IV the station tree specifies which registers communicate. Internal stations may hold unknown data even when every group weight is fixed.

For circuits without intermediate measurements, Rosenbaum~\cite{r11} relates depth on nearest-neighbor lattices to the distance over which a single output can depend on its inputs. For example, nonadaptive fan-out on a square grid has depth \(\Theta(\sqrt n)\). A different constraint arises when many qubits must cross the same edge. Yuan and Zhang~\cite{r12} characterize the worst-case depth overhead of compilation by the routing number. Exchanging the contents of the two subtrees of the root would require a linear number of transfers across a single edge. To evaluate a symmetric function, the information needed from each subtree is just its weight.

Our three resources are depth, size and clean space \(A\). For the oracle, \(A\) counts all extra qubits required to start and end at zero. If \(A_{\mathrm{dirty}}\) distinct additional qubits of arbitrary state are touched, including in transit, the used width is \(n+1+A+A_{\mathrm{dirty}}\). Borrowing an input adds nothing to \(A_{\mathrm{dirty}}\). The physical capacity \(2^{L_{\mathrm{phys}}+1}-1=O(n)\) bounds this width from above. Idle sites count toward capacity alone. All sites outside the prescribed zero registers may have unknown initial states.

Following Ref.~\cite{r4}, write \(D(U)\) for the depth and \(S(U)\) for the size of a circuit \(U\). A layer contains elementary gates with disjoint supports. The depth counts all layers and the size counts all elementary gates, including routing, the target update and uncomputation. The circuits use no measurements. Our Clifford+$T$ circuits use single-qubit Clifford gates, T gates and edge CNOTs. The Fourier construction also permits exact controlled phases on edges.

To compare with the one-qubit gates and CNOTs of Ref.~\cite{r4}, use \(2ab=a+b-(a\oplus b)\). Apply phases of angle \(\theta/2\) to each of \(a,b\), compute their parity on one endpoint, apply a phase of angle \(-\theta/2\) there and undo the parity. These three one-qubit gates and two edge CNOTs supply exactly the phase \(e^{i\theta ab}\). The simulation has constant overhead in this gate model. The bounds do not include synthesizing these rotations to finite precision over a fixed gate set.

\subsection{Achievable bounds and optimality}
The depth and size bounds in Table~I are tight up to constant factors for the Fourier circuit whenever the function is nonconstant.

The light-cone argument for parity~\cite{r13} extends to every nonconstant symmetric Boolean function. For nonconstant \(g\), choose \(0\le k<n\) with \(g(k)\ne g(k+1)\). For any input position, fix exactly \(k\) of the other bits to one. Flipping the chosen bit changes the output. The output also depends on \(t\), so its cone covers at least \(n+1\) initial qubits.

Each layer at most doubles the cone size and each two-qubit gate adds at most one qubit. Hence depth is at least \(\lceil\log_2(n+1)\rceil\) and at least \(n\) two-qubit gates are needed. Counting alone obeys the same bounds. Its low output bit is parity, so its cone contains every input wire. The structural cone also contains the output wire itself at time zero, since tracing a gate backward retains both incident wires. That wire is distinct from the inputs even though it starts at zero. These arguments allow any connectivity and workspace.

With edge gates, tracing one layer backward increases the radius of the cone by at most one edge~\cite{r11}. At depth \(d\), the \(n+1\) distinct input and target sites must therefore fit in a ball of radius \(d\) about the output. Such a ball contains at most \(2d+1\) sites on a chain and \(1+2d(d+1)\) on a square grid, since the shell at positive distance \(j\) has at most \(4j\) sites. This gives depth \(\Omega(n)\) and \(\Omega(\sqrt n)\), respectively, for any placement. The latter matches the standard grid upper bound in Ref.~\cite{r3}. Intermediate measurements with classical feedforward fall outside this argument.

The asymptotic schedules apply for all sufficiently large \(n\). At the finitely many remaining sizes use the same height bound. For each output bit apply a mixed-control flip for every input string on which it should toggle. Appendix~A needs only one spare site of arbitrary state, available even at the smallest size. For the Boolean task leave the designated clean word idle if unnecessary. Finite maxima affect only the constants.

\section{Pipeline and block methods}
A subtree with many inputs can send its weight through one edge in logarithmic time. If every parent waits for both complete words, these delays accumulate along a path to the root. A bit-serial adder needs only the next pair of bits and the carry from the preceding pair. This allows adjacent levels to work on different bits of the same sum. Each leaf supplies either a single input bit or the successive bits of a block weight.

\subsection{The pipeline method}
\textbf{Proposition 1.} On a perfect binary tree of height \(\lceil\log_2 n\rceil+5\), the symmetric Boolean oracle admits a Clifford+$T$ circuit of depth \(O(\log n)\) and size \(O(n)\) with \(O(n)\) clean ancillas.

\begin{figure}[!tbp]\centering\includegraphics[width=\columnwidth]{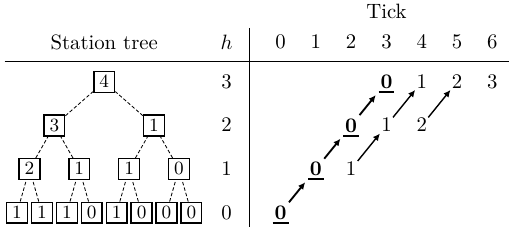}\caption{Bit-serial addition for \(\mathcal{H}=3\). The boxes give the weights and the schedule lists bit indices. Underlining marks the least significant bit. The arrows trace a single bit index up the tree.}\label{fig:pipeline}\end{figure}

\textbf{Bit-serial counting.} In a station tree of height \(\mathcal{H}=\lceil\log_2 n\rceil\), place the inputs at the leaves in bit-reversed order and pad unused leaves with zeros. As in bit-serial switching networks~\cite{r14}, communication is measured in individual bits. All leaves emit their bits at tick zero. A station at height \(h\) emits bit \(j\) of its weight at tick \(h+j\) for \(0\le j\le h\), including leading zeros (Fig.~\ref{fig:pipeline}).

For \(0\le j<h\), both children emitted their bits \(a_j,b_j\) at tick \(h+j-1\). The only information needed from earlier columns is the carry \(c_j\), with \(c_0=0\). Taking \(s_j\) to be the parity and \(c_{j+1}\) the majority of these three bits gives

\begin{equation} a_j+b_j+c_j=s_j+2c_{j+1}. \end{equation}
The weighted sum of these identities cancels the internal carries. Only \(c_h\) remains to be sent at tick \(2h\). Thus the entire count takes \(2\mathcal{H}+1\) ticks. In Fig.~\ref{fig:pipeline} the root starts adding the weights three and one at tick 3, while its children are still computing their higher bits.

The children need their output qubits again at the next tick. Swapping the two incoming bits and the old carry into three vacant history positions clears the outputs and the local carry while keeping the addition reversible~\cite{r15}. The saved triple controls the gates that write the new sum bit and carry (Appendix~B).

\begin{figure}[!tbp]\centering\includegraphics[width=\columnwidth]{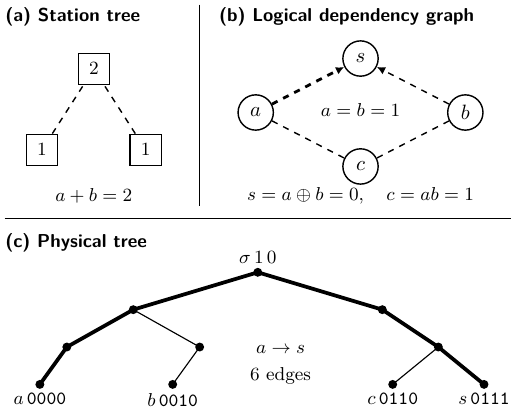}\caption{Three views of one addition in Fig.~\ref{fig:pipeline}. Panel (a) gives the weights and (b) shows the dependencies after storage, omitting the zero carry. In (c), appending track labels to \(\sigma\,1\) gives the physical sites. The heavy path implements \(a\to s\).}\label{fig:mapping}\end{figure}
Figure~\ref{fig:mapping} shows why the station tree alone does not determine the gate schedule. Even with zero incoming carry, both outputs depend on both inputs. Gates that share a control need separate layers, and even gates on disjoint operands may have intersecting routes.

An internal station has \(h+1\) history cells, each with two tracks for each of the three bits. Before every addition after the first, exchange the occupied track in cell \(\kappa\) with the zero track in cell \(\kappa+1\) for \(0\le\kappa<h\), then interchange the track roles. All endpoints are distinct. The new head is vacant and the old data track is empty because at most \(h\) triples are saved. The last emission needs only the carry.

\textbf{From stations to sites.} The station label \(\sigma\) is its path from the station-tree root, with 0 for left and 1 for right. Keep leading zeros. The children have labels \(\sigma0,\sigma1\). The depth and height are \(d_\sigma=|\sigma|\) and \(h_\sigma=\mathcal{H}-d_\sigma\), abbreviated to \(d,h\) when the station is clear. Read the full string \(\sigma\,1\,0^\kappa\,\mathrm{bin}_4(\tau)\) from the physical root to locate track \(\tau\) of cell \(\kappa\), where \(0\le \kappa\le h_\sigma\). Removing the four track bits leaves a final 1 that separates \(\sigma\) from the cell index. The addresses are distinct and the maximum depth is \(d_\sigma+1+h_\sigma+4=\mathcal{H}+5\). The prefixes \(\sigma\,1\,0^\kappa\) lie along one branch. Each track address extends its prefix by four edges, so qubits in adjacent cells are at most nine edges apart. Neighboring station heads are also a bounded distance apart.

At station \(\sigma=00\) the highlighted dependency in Fig.~\ref{fig:mapping} spans six physical edges. Moving one operand to the last edge and retracing the swaps after the gate restores the intervening qubits in arbitrary states (Appendix~A).

\begin{figure}[!tbp]\centering\includegraphics[width=\columnwidth]{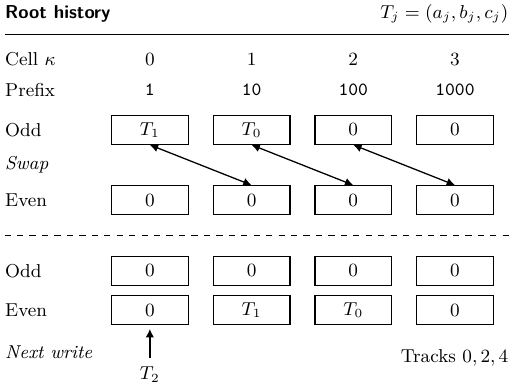}\caption{Second root shift for \(\mathcal{H}=3\). Each slot holds \(T_j=(a_j,b_j,c_j)\) or three zeros. Double arrows pair the swaps that free the head for \(T_2\).}\label{fig:history}\end{figure}

In Fig.~\ref{fig:history} the root shifts its first two triples from odd to even tracks. The route from \(1\,0011\) to \(10\,0010\) passes through \(1\,0001\), the starting site of another swap. The depth thus depends on how many routes meet at a vertex.

\textbf{Lemma~1 (parallel routing on a tree).} Consider independent operations on disjoint operands. Each operation uses a connected subtree for at most \(D_0\) layers, including routing and restoration of all temporary sites. If each vertex belongs to at most \(C\) such subtrees, the batch has depth at most \(C D_0\). Appendix~A gives the coloring argument.

A tick consists of a constant number of batches of local gates and swaps. Within a batch the endpoints are distinct. Every path through a vertex has an endpoint within a fixed distance of it. Since the physical degree is at most three, only a constant number of endpoints lie in this neighborhood. Thus \(C=O(1)\). The bounded distances also give \(D_0=O(1)\), so Lemma~1 gives constant depth per tick. In Fig.~\ref{fig:mapping} we first separate gates that share a control. In Fig.~\ref{fig:history} the swaps already have distinct operands, and coloring separates the intersecting routes.

A station moves \(O(h+1)\) qubits per active tick. There are \(2^{\mathcal{H}-h}\) stations of height \(h\), each active for \(h+1\) ticks. Their combined gate count over all heights is

\begin{equation} O\left(2^{\mathcal{H}}\sum_{h=0}^{\mathcal{H}}\frac{(h+1)^2}{2^h}\right)=O(n). \end{equation}
With three pairs per cell and a constant number of additional tracks, each station uses \(O(h+1)\) initialized qubits. Summing \(2^{\mathcal{H}-h}(h+1)\) over the heights gives \(O(n)\), including padding and the root tracks.

For counting alone, the root writes each bit to cell zero on a separate pair of tracks, shifting earlier bits one cell before each write. Bit \(j\) thus ends in cell \(\kappa=\mathcal{H}-j\). Parallel CNOTs write the low \(m\) bits into a nearby zero register \(W\). Running the pipeline backward clears the histories and carries. For the Boolean oracle we first use the emitted bits to control the target update.

\textbf{Pipelined evaluation.} Stream the weight back down, retaining one address bit per level. The low \(\mathcal{H}\) bits select a leaf \(u\) by a sequence of prefix flags. The last bit \(w_{\mathcal{H}}\) reaches every leaf and selects between the compiled constants \(g(u)\) and \(g(u+2^{\mathcal{H}})\), with zero extension. Only the flagged leaf contributes to the XOR at the root. Appendix~B shows how the downward stream vacates the root channel in time for every emission.

XOR the result into the arbitrary target, undo the reduction and leaf operations, and clear the flags. Reverse distribution and counting together so that each bit returns just before its emission is undone. At depth \(d\) the traffic is \(O(2^d(\mathcal{H}+1-d))\) bits. Summing over levels gives linear work in logarithmic depth, including reversal. The history at height one alone already uses linear clean space.

\subsection{The block method}
\textbf{Theorem~1.} On a perfect binary tree of height \(\lceil\log_2 n\rceil+7\), the symmetric Boolean oracle admits a Clifford+$T$ circuit of depth \(O(\log n)\) and size \(O(n)\), with \(O(n\sqrt{\log n}/2^{\sqrt{\log n}})\) clean ancillas and total width \(O(n)\).

Most initialized space in Sec.~III~A goes to short histories near the leaves. Replace the bottom \(\mathcal{R}=\lfloor\sqrt L\rfloor\) levels of the index tree by independent counters. The \(\mathcal{P}=2^{L+1-\mathcal{R}}\) blocks have \(2^{\mathcal{R}}-1\) input sites each, so \(\mathcal{R}\) bits suffice for each weight. Appendix~G assigns additional tracks to the histories and local operations. Each block can spend \(O(\mathcal{R}^2)\) layers because the blocks run in parallel and \(\mathcal{R}^2\le L\). Its gate budget is \(O(2^{\mathcal{R}})\) for linear total size.

The block size follows Ref.~\cite{r3}. On the tree, the same depth and size bounds must also cover the routes for addition and the evaluation of the Boolean function.

\begin{figure}[!tbp]\centering\includegraphics[width=\columnwidth]{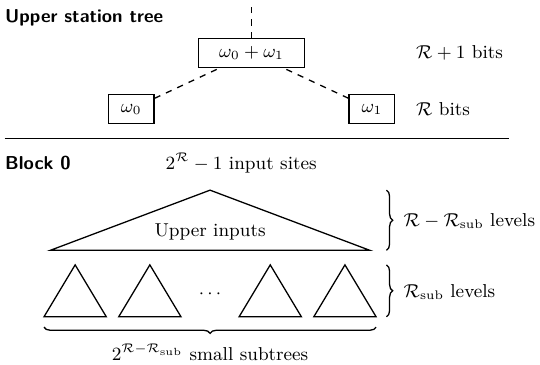}\caption{Two leaf stations of the upper pipeline, with one block shown in detail. Each vertex in the block represents an input index. Since the upper region contains fewer inputs than there are small trees, each small tree takes at most one additional input.}\label{fig:blocks}\end{figure}

Each block supplies the weight at one leaf of the upper station tree (Fig.~\ref{fig:blocks}). Divide the block's bottom \(\mathcal{R}_{\mathrm{sub}}=\lceil2\log_2\mathcal{R}\rceil\) levels into \(2^{\mathcal{R}-\mathcal{R}_{\mathrm{sub}}}\) small trees. Each has \(\Theta(\mathcal{R}^2)\) sites, enough to pay for one full word transfer across the block per tree. Giving each small tree a clean word, however, would forfeit the space saving.

Adding a weight to a register also occurs in the circuit of Kr{\"u}ger and Mauerer~\cite{r16}, Fig.~9, where the application starts the register at zero. Here each small tree \(i\) must add a selected weight \(w_i\) to a word \(B_i\) of width \(\mathcal{R}+1\) for every initial value \(b_i\). Following the cancellation in Ref.~\cite{r4}, Eq. (9), we subtract the old sum of the words from the block accumulator and add the new sum after the parallel updates. We undo each merge immediately after using its result, then undo the local updates after the second merge has been reversed. The accumulator gains

\begin{equation} \sum_i\left[((b_i+w_i)\bmod 2^{\mathcal{R}+1})-b_i\right]\equiv\sum_i w_i\pmod{2^{\mathcal{R}+1}}. \end{equation}
\textbf{Covering the inputs in two passes.} Reserve three borrowed words \(B_{\mathrm{rec},i},B_{\mathrm{inc},i},B_{\mathrm{aux},i}\) of width \(\mathcal{R}+1\) and a flag near each small-tree root. First take \(B_i=B_{\mathrm{inc},i}\) and increment it directly for inputs on \(B_{\mathrm{rec},i}\) and the flag, plus at most one input from above (Fig.~\ref{fig:blocks}). This pass has only \(O(\mathcal{R})\) controls. It restores the target and its helper \(B_{\mathrm{aux},i}\) before their own inputs are counted.

The second pass counts all remaining inputs into \(B_i=B_{\mathrm{rec},i}\), reusing the flag. The first pass has already counted the inputs on this word and on the flag. Up to \(O(\mathcal{R}^2)\) inputs now share a target. The recursion acts on its low \(\mathcal{R}_{\mathrm{sub}}+1\) bits, followed by a single width extension. Both sums still use the full width.

\textbf{Lemma~2 (counting into a borrowed word).} Fix \(m_{\mathrm{rec}}\ge2\) and \(n_{\mathrm{rec}}=2^{m_{\mathrm{rec}}}-1\). On an \(r\)-level perfect tree of \(t=2^r-1\) input sites, add the weight of a selected list to a disjoint arbitrary word of width \(\ell\ge r+1\) modulo \(2^\ell\). Allow the local word, flag and helpers of Appendix~C with bounded-length connections as in Appendix~G. The circuit restores the list and all helpers, uses no clean ancillas and has Clifford+$T$ depth \(O(t^{\log_{n_{\mathrm{rec}}}m_{\mathrm{rec}}}r^2+\ell)\) and size \(O(t+\ell^2)\).

For triples, \(m_{\mathrm{rec}}=2\). Storing parity and majority simultaneously on two of the three input qubits would leave just one qubit to distinguish the three inputs of weight one. We therefore compute parity on one representative per triple, recurse on these representatives and undo the parity computation. We then reuse the same sites for majority, increasing the bit offset by one. In general, a group supplies one representative in each of \(m_{\mathrm{rec}}\) successive branches. Appendix~C proves the lemma and shows how to restore partially processed groups.

The width extension accounts for a carry that the narrow count alone would lose. Since \(w_i<2^{\mathcal{R}_{\mathrm{sub}}}\), a wrap occurs exactly when the top bit of the low part falls from one to zero. A borrowed flag and two signed increments correct the high part for either initial flag value. The full width is needed only at this stage of the local update.

\begin{figure}[!tbp]\centering\includegraphics[width=\columnwidth]{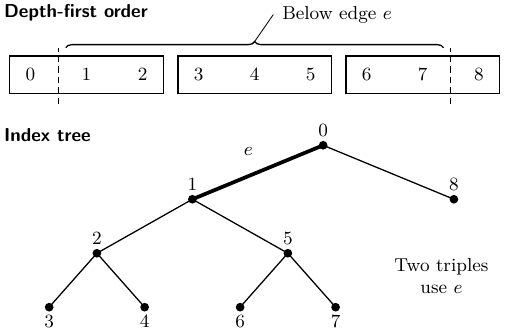}\caption{Nine inputs in a fragment of the index tree, numbered in depth-first order. The marked edge separates positions 1 through 7 from the two endpoints. Only the outer triples cross it.}\label{fig:triples}\end{figure}
In depth-first order the inputs below any edge form a contiguous interval. In Fig.~\ref{fig:triples} two disjoint triples cross the marked edge. They straddle the ends of the interval below it. Restricting the list to the first member of each triple preserves the interval property at the next step.

At most two groups therefore cross any edge in a round. This bounds congestion, whereas the gate count depends on the sum of the path lengths. Appendix~C shows that the number of groups falls fast enough to pay for longer paths and repeated branches together. With \(r=\mathcal{R}_{\mathrm{sub}}\) the narrow part of Lemma~2 takes depth

\begin{equation} O\big((2^{\mathcal{R}_{\mathrm{sub}}})^{\log_3 2}\mathcal{R}_{\mathrm{sub}}^2\big)=O\big(\mathcal{R}^{2\log_3 2}\log^2 \mathcal{R}\big)=O(\mathcal{R}^2). \end{equation}
Lemma~2 gives \(O(\mathcal{R}^2)\) gates including the width extension. The first pass fits the same depth and gate budgets by interleaving its words once for all local controls and routing the one external control separately (Appendix~C).

\textbf{Merging across small trees.} Each round adds the right word of each pair to the left one modulo \(2^{\mathcal{R}+1}\). Permute the two words into interleaved order along their connected region, add and undo the permutation (Appendix~A). The region has \(O(\mathcal{R})\) sites. Thus each pair costs \(O(\mathcal{R})\) depth and \(O(\mathcal{R}^2)\) gates. Pairs in one round use disjoint index subtrees. There are \(\mathcal{R}-\mathcal{R}_{\mathrm{sub}}\) rounds and \(2^{\mathcal{R}-\mathcal{R}_{\mathrm{sub}}}-1\) additions per merge.

Both passes, with their old and new sums, cost \(O(\mathcal{R}^2)\) depth and \(O(2^{\mathcal{R}-\mathcal{R}_{\mathrm{sub}}}\mathcal{R}^2)=O(2^{\mathcal{R}})\) gates per block. Each accumulator started at zero and now holds just its block weight. Its extra high bit vanishes because fewer than \(2^{\mathcal{R}}\) inputs belong to the block. All borrowed words have been restored. The total weight still has to be formed.

For \(\mathcal{H}_{\mathrm{top}}=L+1-\mathcal{R}\), the upper pipeline has \(\mathcal{P}\) leaves, each emitting a block weight low bit first. A station at height \(h\) emits \(h+\mathcal{R}\) bits starting at tick \(h\). The root therefore emits \(L+1\) bits. For counting alone, copy the low \(m\) bits to the zero output and reverse both stages.

Appendix~B specifies how to extend each history into a distinct block. Only \(O(\mathcal{R})\) ticks need transfers at block boundaries in either direction. Allowing \(O(\mathcal{R})\) layers for each such tick gives depth \(O(L+\mathcal{R}^2)\). Summing the history lengths and their squares with multiplicities \(\mathcal{P}/2^h\) gives \(O(\mathcal{P}\mathcal{R})\) clean ancillas and \(O(\mathcal{P}\mathcal{R}^2)\) gates.

\textbf{Evaluation by blocks.} Use the total weight \(w=u+2^{\mathcal{H}_{\mathrm{top}}}v\) as the address. Its low \(\mathcal{H}_{\mathrm{top}}\) bits select block \(u\), by its index, without comparing individual block weights. All blocks receive the remaining \(\mathcal{R}\) bits as a local address \(v\). The prefix flag of block \(i\) is set exactly when \(i=u\). This split covers every possible weight, including the endpoint when \(n\) is a power of two.

Tree routing~\cite{r17} and lookup with borrowed qubits~\cite{r18} allow us to avoid storing a clean result at every possible address. In each block the top seven bits of \(v\) select one of 128 branches. For each branch the other \(\mathcal{R}-7\) bits route a bus through the same sites. Compile flips at leaves with function value one, extending \(g\) by zero. Appendix~D fits the channels and switches within the block depth.

Use the paired queries of Ref.~\cite{r4}, Eq. (B10). A borrowed bus \(B\) starting at \(b\) returns with \(b\oplus q\) and then \(b\) for branch value \(q\). After each call XOR the bus into a clean local result only if both the block flag and branch selector match. The two contributions leave exactly \(q\) on a match. Their controls and target leave the routing data intact, so the second query restores even the off-path data.

Only the selected block can contribute a nonzero result. An XOR reduction of the local results updates \(t\) to \(t\oplus g(w)\) once. Undo the reduction and local evaluations while the address is available. Clear the flags, reverse the joint schedule of address distribution and upper additions, then reverse the block counters.

Moving \(O(\mathcal{R})\) address bits one at a time takes \(O(\mathcal{R}^2)\) layers per branch. Channels near the leaves carry only the last few items, so the internal route takes \(O(2^{\mathcal{R}-7})\) gates (Appendix~D). Two queries for each of 128 branches and the reverse computation fit the same per-block bounds as counting.

Appendix~G places the upper histories, block counters and query registers on the same tree. The block circuits use \(O(\mathcal{P}2^{\mathcal{R}})=O(n)\) gates, which also covers the upper pipeline since \(\mathcal{R}^2=O(2^{\mathcal{R}})\). The depth is \(O(L+\mathcal{R}^2)=O(\log n)\). Block words, addresses, flags, results and histories use \(O(\mathcal{P}\mathcal{R})\) clean qubits. Substituting \(\mathcal{P}=2^{L+1-\mathcal{R}}\) and \(\mathcal{R}=\sqrt{\log n}+O(1)\) proves Theorem~1.

\subsection{Clean space for simultaneous readout of exact block weights}
Between the local counts and the first tick of the upper pipeline, all exact block weights are available simultaneously. This requirement alone imposes a lower bound on clean space. We apply the largest-preimage argument for reversible embeddings~\cite{r19} to the state of the designated qubits at that instant. No measurement is involved.

Let disjoint blocks contain \(n_i\) input bits each. Suppose that at one common instant each block's exact binary weight occupies \(m_i=\lceil\log_2(n_i+1)\rceil\) designated qubits, disjoint across blocks. Allow arbitrary reversible recoding on all other sites. For the Boolean oracle, the number \(A\) of clean ancillas then satisfies

\begin{equation} A\ge \sum_i\left[m_i+\log_2\binom{n_i}{\lfloor n_i/2\rfloor}-n_i\right]. \end{equation}
Restrict each block to weight \(\lfloor n_i/2\rfloor\), so that every designated bit is fixed. Let \(n_{\mathrm{free}}\) count all other unrestricted initial qubits besides the block inputs, including any unrestricted target and any independent dirty qubits. The restricted space has dimension \(2^{n_{\mathrm{free}}}\prod_i\binom{n_i}{\lfloor n_i/2\rfloor}\). Its image has dimension at most \(2^{n_{\mathrm{free}}+A+\sum_i(n_i-m_i)}\). A unitary preserves dimension. Cancelling \(2^{n_{\mathrm{free}}}\) and taking logarithms gives the bound. The arbitrary target contributes to both dimensions and cancels out. For counting alone, the \(m\) output qubits also start at zero, so the same proof gives the bound with \(A+m\) in place of \(A\).

The central binomial estimate gives \(\tfrac12\log_2 n_i+O(1)\) per large block. Balancing the inputs across the blocks at the station-tree leaves in Sec.~III~B gives \(n_i=\Theta(2^{\mathcal{R}})\) in each of the \(\mathcal{P}\) blocks. The lower bound is then \(\Omega(\mathcal{P}\mathcal{R})\), matching the clean space of that construction. The argument relies on fixing all the weight registers at once. If a borrowed word changes from \(b_i\) to \(b_i+w_i\) modulo its capacity, fixing \(w_i\) still leaves the word free to vary with \(b_i\). Section IV uses these changes to recover the total without exposing a row of block weights.

\section{Tree summation with one clean register}
\textbf{Theorem~2.} On a perfect binary tree of height \(\lceil\log_2 n\rceil+7\), the symmetric Boolean oracle admits circuits with \(O(n)\) gates, \(m\) clean ancillas and total width \(O(n)\). The depth is \(O(\log n\log\log n)\) with Clifford+$T$ or \(O(\log n)\) with additional exact controlled phases.

The space bound in Sec.~III~C depends on being able to read every block weight at the same instant. To form the total, it suffices to know how much the sum of the borrowed words has changed. One clean accumulator at the root can record that difference. Larger groups leave fewer words to sum and allow more gates per word at linear total size. The depth of local counting limits how large the groups can be.

\subsection{Collecting changes in borrowed words}
In the phase cancellation of Ref.~\cite{r4}, Eq. (9), a common shift changes the phase of each block. Here Lemma~2 changes each borrowed word by a different weight. Taking the difference of two modular sums removes the initial words. This arithmetic form also works with Clifford+$T$ alone.

Each bottom group spans \(\mathcal{R}_{\mathrm{group}}\) levels at the bottom of the index tree and supplies one leaf of a station tree of height \(\mathcal{H}=L+1-\mathcal{R}_{\mathrm{group}}\). For one batch, let \(V\) count each group's selected inputs into its borrowed leaf word. Let \(U_\Sigma\) add the sum of all leaf words to \(W\) modulo \(N\), preserving the summands. The sum may include internal station words, provided both calls use the same operands and \(V\) preserves these internal values. The following arrows give the execution order.

\begin{equation} U_\Sigma^{-1}\quad\longrightarrow\quad V\quad\longrightarrow\quad U_\Sigma\quad\longrightarrow\quad V^{-1}. \end{equation}
Let \(b_i\) be the initial value of a borrowed leaf register \(B_i\) of width \(s_i\ge m\), \(w_i\) its increment, and \(c\) the unchanged contribution from internal stations. The change in \(W\) modulo \(N\) is

\begin{equation}\begin{aligned}\Delta W&=-c-\sum_i b_i+c\\&\quad+\sum_i((b_i+w_i)\bmod 2^{s_i})\\&\equiv\sum_i w_i\pmod{N}.\end{aligned}\end{equation}
Since \(N\mid 2^{s_i}\), a wraparound in a leaf word contributes zero modulo the output modulus. A shorter word can give the wrong answer even for a single input. For example, incrementing a three-bit word from 7 to 0 contributes 9 modulo 16, although the increment is only 1. The segmented sum uses \(L+1\) bits per station and the Fourier sum uses \(m\) bits per leaf. The final \(V^{-1}\) restores the leaf words without changing \(W\).

\textbf{Counting the borrowed inputs.} We use three batches \(I_0,I_1,I_2\) as in Ref.~\cite{r4}. Their membership depends on the tree layout. Reserve two disjoint sets of sites in each bottom group, each large enough for a word and a flag. In \(I_0\) borrow the second set and count every group input outside it, including any inputs in the first set. Restore the second set. In \(I_1\) borrow the first set and count only the inputs in the second. At this point every group input has contributed once.

For \(I_2\), exchange each input above the groups with a distinct group root. Count only the incoming bits and reverse the exchanges after the four operations. A displaced root input has already contributed in \(I_0\). The exchanges in Appendix~G preserve internal words. Even a changed internal word would cancel if both sums saw the same value. Appendix~D gives the matching and its routing cost.

After all three batches, the local updates and exchanges have been undone and \(W\) holds \(w\). Counting can stop here. It uses \(m\) initialized output qubits and no additional clean ancillas. For the Boolean oracle we follow Refs.~\cite{r3} and~\cite{r4}, XOR \(g(w)\) into \(T\), restore the query workspace and reverse the three batches to clear \(W\). Each batch uses one inverse sum and one forward sum, giving six calls for counting and twelve for the complete oracle.

Use the paired queries of Sec.~III~B with \(W\) as the sole address. The high bits select a branch and the remaining bits direct its bus. With no block index to reduce, the two controlled XORs can act directly on \(T\). The second query restores all routing data before inverse counting.

\textbf{Streaming the address.} For sufficiently large \(L\), take \(a_{\mathrm{query}}=\min(m,L+1-7)\) path bits. Moving each address bit separately to the root could cost quadratic depth in the address length. Instead load the \(a_{\mathrm{query}}\) low bits of \(W\) into \(P_0,\ldots,P_{a_{\mathrm{query}}-1}\), most significant of these first. Keep the selectors fixed and take \(P_{a_{\mathrm{query}}}\) as the bus. Swap \(D_\kappa\) with \(P_{\kappa+1}\) for \(0\le \kappa<a_{\mathrm{query}}\) in parallel, then swap \(P_\kappa\) with \(D_\kappa\) for \(0\le \kappa\le a_{\mathrm{query}}\). The old contents of \(P_{\kappa+1}\) now occupy \(P_\kappa\) for every \(\kappa<a_{\mathrm{query}}\). Each advance supplies the next item in constant depth. Each query undoes its own advances. After both target operations undo the loading swaps (Appendix~D).

With the placement in Appendix~G, Lemma~2 and Appendix~D cover local counts, exchanges, evaluation and their inverses in logarithmic depth and linear size. Write \(D_\Sigma,S_\Sigma\) for the depth and size of a sum. Its inverse has the same cost, so the complete oracle satisfies

\begin{equation}D=O(D_\Sigma+\log n),\qquad S=O(S_\Sigma+n).\end{equation}
\subsection{Segmented addition in Clifford+T}
Carry lookahead~\cite{r20} and ancilla-free addition~\cite{r21} both give logarithmic depth for two words with unrestricted connectivity. On the tree, a parent must be able to read its children's low bits while their high bits are still changing. Treating tree height and word width as independent parameters lets the same schedule handle both full words and short columns.

\textbf{Lemma~3 (segmented tree sum).} On a perfect binary station tree of height \(\mathcal{H}\) with arbitrary \(\ell_{\mathrm{word}}\)-bit words \(b_v\), write the subtree sums \(y_v=(b_v+\sum_c y_c)\bmod 2^{\ell_{\mathrm{word}}}\) in place, where \(c\) ranges over the children of \(v\). Under the track conditions of Appendix~F this map and its inverse require no clean ancillas. Each has Clifford+$T$ depth \(O((\mathcal{H}+\ell_{\mathrm{word}})\log(\mathcal{H}+\ell_{\mathrm{word}}+1))\) and uses \(O((\mathcal{H}+\ell_{\mathrm{word}})^2)\) gates per station.

\textbf{Proof.} Leaves keep their words. Each internal sum includes the station's initial word, which can be recovered by subtracting the child sums. To schedule the updates, label bit \(j\) at height \(h_v\) by \(h_v+j\). The labels order availability and can span several gate layers. A child precedes its parent by one label at equal bit weight. At a cut we must therefore account for both the carry and a possible extra completed bit in each child.

For a recursive call on the label interval \([a,b)\), clip \(a-h_v,b-h_v\) to \([0,\ell_{\mathrm{word}}]\) to get \(\ell_v,u_v\). Let \(x_v\) be the value of bits \([\ell_v,u_v)\) on entry, with their original weights. An empty slice has value zero. The call changes only these slices and returns \(y_v=(x_v+\sum_c y_c)\bmod 2^{u_v}\) at every station. We have \(\ell_c\ge\ell_v\) and \(u_c\ge u_v\), so the sum fits the parent slice and child truncation loses no bit needed there. The full call uses \([0,\mathcal{H}+\ell_{\mathrm{word}})\). For a single label any active child bit lies above the parent slice. The identity suffices.

Choose a cut \(s\) so that the two lengths differ by at most one. Write \(k_v\) for \(s-h_v\) clipped to \([0,\ell_{\mathrm{word}}]\). By induction the left call returns \(y_v^-=(x_v+S)\bmod 2^{k_v}\), where \(S=\sum_c y_c^-\) sums the completed left slices of the children. The upper bits still hold their input values. Subtract \(S\) modulo \(2^{k_v}\) from the left slice to recover the original low bits. Then add \(S\) modulo \(2^{u_v}\) to the full slice. This recovers the completed low bits and transfers the entire contribution from the left to the upper bits.

\begin{figure}[!tbp]\centering\includegraphics[width=\columnwidth]{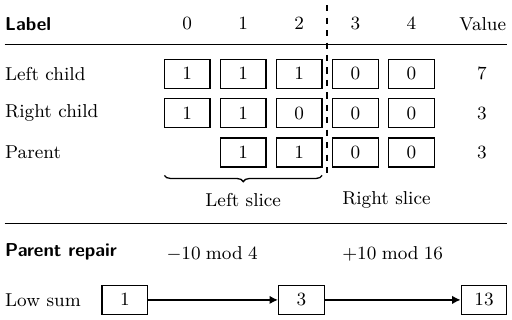}\caption{The cut follows the labels, so bits in one column can have different weights. At the parent, the short subtraction recovers the original low bits before the longer addition transfers the children's contribution to the high bits.}\label{fig:cut}\end{figure}

In Fig.~\ref{fig:cut} the parent has height one and the label interval is \([0,5)\). At the cut \(s=3\), each child has completed three bits while the parent has completed only two. The child values 7 and 3 give \(S=10\). The parent starts at 3, so its completed low slice holds 1. Subtracting 10 modulo 4 recovers 3, and adding 10 modulo 16 then gives 13. Of the three units gained by the high part, two come from the carry in \(3+3+3\) and one from the first child's bit of weight 4.

After the correction the right slice holds \(((x_v+S)\bmod 2^{u_v})-y_v^-\) in its original weights. Denote the output of the right call by \(y_v^+\). By induction that recursion adds \(\sum_c y_c^+\) to its input modulo \(2^{u_v}\). Since \(k_c\ge k_v\), it leaves the completed low bits intact. Recombining the disjoint slices gives

\begin{equation}y_v^-+y_v^+\equiv x_v+\sum_c(y_c^-+y_c^+)\pmod{2^{u_v}}.\end{equation}
The left side lies in \([0,2^{u_v})\), so it is exactly the required residue. An empty right slice makes the two corrections cancel. An empty left slice can still require the addition. For example, at \(s=1\) a height-one parent receives bit zero from its children.

A parent reads only the completed left slice of child \(c\), namely \(y_c^-\). The short subtraction can change this value temporarily, but the subsequent addition restores it. To keep the parent from reading it during the correction, we group parents by depth parity and complete both operations for one parity before starting the other. Either parity may go first.

No register for \(S\) is needed. Process the children successively in each operation. Align bits by weight, start at the first overlap and discard source bits above the target. Skip an empty overlap. If only \(\ell\) source bits remain for a longer target suffix, pad them with a disjoint borrowed word \(z\). The padding adds \(2^\ell z\) in suffix units. Subtract \(z\) from the corresponding high part to cancel it, retaining any carry from below. Reverse the two operations for subtraction. Appendix~A implements the additions of Ref.~\cite{r22} and the permutations including their returns.

For an interval of length \(\lambda\), keep each active slice at the head of its track in increasing bit order. The full words start this way. The left slice is already a prefix. After the correction, permute the right slice to the front, recurse and undo that permutation. Thus even a slice far up the word moves only within its current interval. The three stations of a correction, including their padding tracks, use a connected region of \(O(\lambda)\) sites on the auxiliary tree of Appendix~F. Distinct parents in one parity round have disjoint station sets.

Appendix~A and Lemma~1 give \(O(\lambda)\) layers and \(O(\lambda^2)\) gates per station at a cut. At subdivision depth \(d\) the successive intervals have total length at most \(\mathcal{H}+\ell_{\mathrm{word}}\) and maximum length at most \(\lceil(\mathcal{H}+\ell_{\mathrm{word}})/2^d\rceil\). Summing the lengths over levels gives the depth in Lemma~3. Bounding the sum of squares at each level by the product of these two lengths gives the size bound by a geometric sum. Reverse the entire schedule for the inverse. All padding and permutations use borrowed qubits.

\textbf{Full-width sum.} Set \(\ell_{\mathrm{word}}=L+1=\Theta(m)\). Transfer the low \(m\) bits of the root sum by modular addition to the adjacent \(W\) track and invert the station circuit. Lemma~3 allows \(O(m^2)\) gates per station. To pay for these gates take \(\mathcal{R}_{\mathrm{group}}=\lceil2\log_2(L+1)\rceil\), giving \(\Theta(m^2)\) sites per group. In Lemma~2 use \(n_{\mathrm{rec}}=31\) and \(m_{\mathrm{rec}}=5\). Since \(5^2<31\), the narrow count takes \(o(m)\) layers and one width extension takes \(O(m)\) (Appendix~D). With \(O(n/m^2)\) stations this proves the \(O(n)\) size and \(O(\log n\log\log n)\) depth bounds in Theorem~2 for Clifford+$T$.

\subsection{Simultaneous modular addition on the tree}
The extra logarithmic factor in Lemma~3 comes from correcting partial sums at every scale. To confine the corrections to short words, the root sends a single word to all leaves. Each leaf adds it to its own word in parallel with the other leaves. Fourier conjugation converts the inverse broadcast addition into a sum at the root.

\textbf{Lemma~4 (simultaneous modular addition).} Let \(Q\) hold \(q\) at the root of a broadcast tree of height \(\mathcal{H}\), with an arbitrary word \(B_v\) of value \(b_v\) at each leaf. Under the track and reservation conditions of Appendix~F, the simultaneous addition \(\mathrm{MADD}\) of Ref.~\cite{r4} preserves \(Q\) and replaces each \(b_v\) by \((b_v+q)\bmod N\). It admits a Clifford+$T$ circuit with no clean ancillas, depth \(O(\mathcal{H}+m)\) and size \(O(2^{\mathcal{H}}(m^2+m^{11/4}\log m))\).

\textbf{Proof.} At each leaf borrow \(m\) rows \(R_j\) of \(m\) qubits each. Subtract their sum from \(B_v\), add \(2^j q_j\) to each row, add the new sum to \(B_v\) and undo the row updates. This second use of the difference in Sec.~IV~A separates the transmission of individual bits from the propagation of carries. The rows gain a total of \(q\).

\begin{figure}[!tbp]\centering\includegraphics[width=\columnwidth]{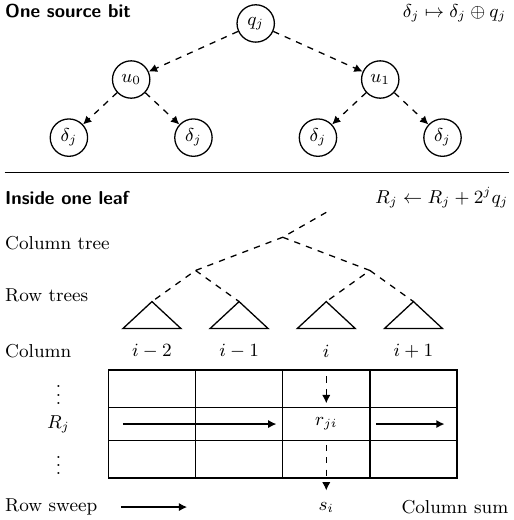}\caption{The upper diagram traces \(q_j\) to the leaf controls, whose initial values are \(\delta_j\). The lower diagram shows four columns at one leaf. Triangles represent row trees. The grid identifies the fragments used in a row sweep or a column sum. Their physical locations are given in Appendix~G.}\label{fig:broadcast}\end{figure}

\textbf{Sending the source bits.} For each \(q_j\) use the two CNOT sweeps of Ref.~\cite{r3}. In Fig.~\ref{fig:broadcast} each child of \(u_0\) receives the old relay bit and then that bit XORed with \(q_j\). The old bit cancels. Reverse only the internal edges to restore the relays while retaining the leaf updates. Appendix~F interleaves successive bits one tick apart and returns the moving tracks, for depth \(O(\mathcal{H}+m)\).

Let \(\delta_j\) be the initial value of the borrowed control. The broadcast \(P\) XORs \(q_j\) into it. On the suffix of \(R_j\) starting at bit \(j\), \(C\) complements all bits when the control is set, and \(\mathrm{Inc}\) adds one modulo the suffix capacity. Exponents \(0,1,-1\) specify the identity, increment and decrement, respectively. Apply \(C,P,\mathrm{Inc}^{\delta_j\oplus q_j},P,\mathrm{Inc}^{-\delta_j},C\) in time order. Between the complements the suffix changes by \((\delta_j\oplus q_j)-\delta_j\). For \(\delta_j=0\) this is \(q_j\). For \(\delta_j=1\) it is \(-q_j\), and the two complements reverse the sign. Thus the row gains \(2^j q_j\) in either case and its control returns to its initial state.

\textbf{Adding the rows.} A direct use of Sec.~IV~B on the \(m\) rows would still cost \(O(m\log m)\) depth. Instead choose \(\ell_{\mathrm{col}}=\Theta(m^{3/4})\) and \(n_{\mathrm{col}}=\lceil m/\ell_{\mathrm{col}}\rceil\). Let \(r_{ji}\) denote the fragment of row \(R_j\) starting at bit \(\ell_{\mathrm{col}}i\), of length \(\ell_{\mathrm{col}}\) or shorter at the end of the row. Each column sum \(s_i=\sum_j r_{ji}\) fits in \(\ell_{\mathrm{sum}}=\ell_{\mathrm{col}}+\lceil\log_2 m\rceil\) bits. In the original bit positions we have

\begin{equation}\sum_j R_j=\sum_{i=0}^{n_{\mathrm{col}}-1}2^{\ell_{\mathrm{col}}i}s_i.\end{equation}
Adjacent column sums can overlap because \(\ell_{\mathrm{sum}}>\ell_{\mathrm{col}}\). Columns two positions apart cannot overlap because \(\ell_{\mathrm{sum}}<2\ell_{\mathrm{col}}\) for large \(m\). Separate the even and odd columns. For \(\epsilon=0,1\), leave the low \(\epsilon \ell_{\mathrm{col}}\) bits of \(B_v\) untouched and add the digits \(s_{2u+\epsilon}\) to the remaining suffix in radix \(2^{2\ell_{\mathrm{col}}}\), starting at \(u=0\). Skip an empty pass and truncate at bit \(m\). The two passes add exactly the displayed sum modulo \(N\). Each pass must still propagate carries through the unknown target.

The operation needed from column \(i\) is a translation \(J_i\) of a target digit by \(s_i\). To realize it, subtract the sum of borrowed station words from the digit, add the fragments to their respective leaf words, add back the new sum and undo the fragment updates. This is the difference calculation of Sec.~IV~A at the digit width. It requires no register initialized to hold \(s_i\). Each column uses its own station tree of height \(\lceil\log m\rceil\) and words of at most \(2\ell_{\mathrm{col}}+1\) bits. Even for a one-bit final digit, the subdivision in Sec.~IV~B takes \(O(\ell_{\mathrm{col}}\log \ell_{\mathrm{col}})\) depth and \(O(m\ell_{\mathrm{col}}^2)\) gates per column (Appendix~E). Concurrent columns use disjoint regions as specified in Appendix~F.

\textbf{Merging two intervals.} Recursively add the two halves of a digit interval in parallel, each modulo its own capacity. Let the low half contain \(t\) complete digits, with capacity \(M_0=2^{2\ell_{\mathrm{col}}t}\), old value \(W_0\), addend \(S_0\) and new value \(W'=(W_0+S_0)\bmod M_0\). A short final digit always lies in the high half. Since \(S_0<M_0\), at most one carry crosses the split. Without a wrap \(W'\ge S_0\). With a wrap \(W'=S_0-(M_0-W_0)<S_0\). Thus the high half needs an increment exactly when \(W'<S_0\).

\begin{figure}[!tbp]\centering\includegraphics[width=\columnwidth]{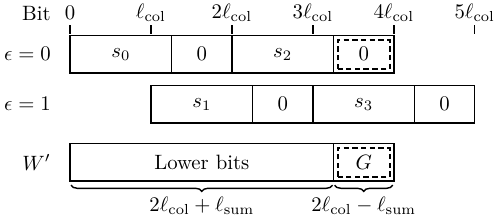}\caption{Each parity pass in this example spans two complete digits, with low bits on the left. The dashed boxes mark the zero padding of \(S_0\) and the corresponding guard \(G\) in \(W'\). The guard bits may initially be nonzero.}\label{fig:columns}\end{figure}

Figure~\ref{fig:columns} shows why this comparison can use space in its own operand. The top \(2\ell_{\mathrm{col}}-\ell_{\mathrm{sum}}\) bits of \(S_0\) vanish. Call the corresponding bits of \(W'\) the guard \(G\). If \(G\ne 0\), then \(W'>S_0\) regardless of the lower bits. If \(G=0\), the comparison uses only the lower bits, and the circuit can temporarily use the guard as zero-initialized workspace on this branch. This is an instance of conditionally clean workspace, as used for multiqubit Toffoli gates by Nie et al.~\cite{r23} and developed further by Khattar and Gidney~\cite{r24}. Here the condition follows from the unused high bits of each padded column sum.

For the even pass in Fig.~\ref{fig:columns}, set \(s_0=3\) and \(s_2=1\). With \(S_0=2^{2\ell_{\mathrm{col}}}+3\), the values \(W'=S_0\) and \(W'=S_0-1\) both have zero guard but give opposite carries. Thus the guard alone cannot decide the comparison.

Vandaele~\cite{r25} gives logarithmic-depth comparison and increment circuits for explicit operands. Here we can only translate by the digits of \(S_0\). On the zero-guard branch use \(J_i^{-1}\) with one extra high bit per digit to obtain the local borrows in parallel. At every digit except the lowest, test the ordinary difference bits for zero~\cite{r26}. Equality passes an incoming borrow on. Otherwise the local borrow decides the result. We can thus update the borrow flags in place. The \(t\) borrow flags and \(t-1\) equality flags fit in the guard for sufficiently large \(m\) (Appendix~E).

Use toggle detection~\cite{r24} to make this conditional comparison coherent. With the original guard intact, XOR \([G=0]\) into a borrowed bit \(e\). Compute a provisional result \(p\), XOR \(ep\) into a different borrowed bit \(d\) and uncompute \(p\). Repeat the entire sequence. Both computations exclude \(e,d\) and the high half and see identical data. Hence the net toggle is \([G=0]p\), even if \(p\) is wrong on every nonzero guard (Appendix~E).

Use this carry XOR in place of \(P\) in the complement and increment sequence above, with \(d\) controlling the high half. Updating the high half cannot change the low comparison, so the second XOR restores \(d\). This completes the merge even for a truncated high half. Appendix~E gives the comparison circuit.

\textbf{Routing and depth.} The same layout must support sums within columns and updates along rows. Attach a row tree to each leaf of an ordered tree of columns. In Fig.~\ref{fig:broadcast} the fragment \(r_{ji}\) contributes to \(s_i\) during a column call. The sweep along \(R_j\) uses the same fragment at a different time. During a row sweep, group consecutive rows into batches of at most \(\ell_{\mathrm{col}}\). Batch \(i_{\mathrm{batch}}\) visits column \(i_{\mathrm{col}}\) at tick \(i_{\mathrm{col}}+i_{\mathrm{batch}}\), numbering columns in sweep order. Only a constant number of bits per row need to cross a column boundary. The connecting subtree for the batch occupies \(O(\ell_{\mathrm{col}}+\log m)\) sites, so each tick costs \(O(\ell_{\mathrm{col}})\) layers. There are at most \(n_{\mathrm{col}}\) batches and fewer than \(2n_{\mathrm{col}}\) ticks per sweep.

During a merge of \(\ell\) digits, run the column calls in parallel. Positioning the flags, propagating the borrow and incrementing the high half take \(O(\ell\cdot\ell_{\mathrm{col}}+\log m)\) further layers using permutations by matchings~\cite{r27}. A flag can wait at a column head through a subtraction. Reserve each connecting subtree until the last restoring swap. Disjoint digit intervals at one level can cross a descendant range only at its two ends. Bounded degree then gives constant vertex congestion, so Lemma~1 schedules the complete reservations in a constant number of batches.

Complete one color before starting the next. At depth \(d\) of the balanced subdivision the longest interval has at most \(\lceil n_{\mathrm{col}}/2^d\rceil\) digits. Summing the longest scan at each level costs \(O(n_{\mathrm{col}}\ell_{\mathrm{col}})\) layers. The column calls cost \(O(\ell_{\mathrm{col}}\log \ell_{\mathrm{col}})\) layers per level. Together the two contributions give

\begin{equation}O(n_{\mathrm{col}}\ell_{\mathrm{col}}+\ell_{\mathrm{col}}\log \ell_{\mathrm{col}}\log(n_{\mathrm{col}}+1))=O(m).\end{equation}
The scans take depth linear in \(m\) and the column term is \(O(m^{3/4}\log^2 m)=o(m)\). Including the time to distribute the source bits gives the depth bound in Lemma~4.

\textbf{Work per leaf.} Each column is used a bounded number of times per merge level. There are \(mn_{\mathrm{col}}\) row fragments and at most \(n_{\mathrm{col}}^2\) batch crossings per sweep, each costing \(O(\ell_{\mathrm{col}}^2)\) gates including the return (Appendix~F). Substituting \(n_{\mathrm{col}}=\Theta(m^{1/4})\) and \(\ell_{\mathrm{col}}=\Theta(m^{3/4})\) gives the following bounds for column calls and row sweeps, respectively.

\begin{equation}\begin{aligned}O(n_{\mathrm{col}}m\ell_{\mathrm{col}}^2\log(n_{\mathrm{col}}+1))&=O(m^{11/4}\log m),\\O(mn_{\mathrm{col}}\ell_{\mathrm{col}}^2+n_{\mathrm{col}}^2\ell_{\mathrm{col}}^2)&=O(m^{11/4}).\end{aligned}\end{equation}
Other permutations cost \(O(m^2)\) gates per leaf by the sum of squared interval lengths in Appendix~F. Bit delivery costs \(O(m^2)\) gates per broadcast station, including reversal. Since there are fewer than \(2^{\mathcal{H}+1}\) stations, these estimates prove Lemma~4.

\subsection{A logarithmic-depth sum by Fourier conjugation}
Fourier conjugation can interchange the control and target of a group addition~\cite{r28}. We use this property for simultaneous addition modulo \(N\). For each word use the Fourier transform of Ref.~\cite{r4}, \((F_m)_{uv}=N^{-1/2}\exp(2\pi iuv/N)\). Let \(F\) be the tensor product of these transforms at the root and leaves. Taking \(W\) as the source \(Q\) gives the sum

\begin{equation}U_\Sigma=F\,\mathrm{MADD}^{-1} F^{-1}.\end{equation}
Write \(M\) for the matrix of the forward broadcast on word values modulo \(N\). For two leaves it sends \((q,b_0,b_1)\) to \((q,b_0+q,b_1+q)\). Its transpose sends the same input to \((q+b_0+b_1,b_0,b_1)\), exactly the operation required at the root. To see why the inverse broadcast occurs between the transforms, take a basis label \(a\). In \(F^{-1}|a\rangle\) the amplitude at \(x\) has phase \(-2\pi a^T x/N\). The inverse broadcast sends \(x\) to \(y=M^{-1}x\), so this phase becomes

\begin{equation}-2\pi a^T My/N=-2\pi(M^T a)^T y/N.\end{equation}
The resulting state is \(F^{-1}|M^T a\rangle\). The final \(F\) therefore adds every leaf value to the root with positive sign and leaves every leaf unchanged. All intermediate registers of the broadcast have already been restored. Linearity gives the same identity on entangled inputs. Linear-depth Fourier transforms are possible on a nearest-neighbor line~\cite{r29}. The root and leaf words occupy distinct tracks (Appendix~G). By Lemma~1 their transforms run in parallel in \(O(m)\) depth with \(O(m^2)\) gates per word. Only these transforms require angles that depend on \(m\). Appendix~F specifies the bit order and crossing times.

\textbf{Choosing the group size.} A group of \(\Theta(m^2)\) sites suffices to cover the cost per station in Lemma~3. The higher gate count per leaf in Lemma~4 calls for larger groups. Increasing the fixed number of inputs combined at each step of Lemma~2 lowers the depth exponent for local counting.

Take \(\mathcal{R}_{\mathrm{group}}=\lceil4\log_2(L+1)\rceil\). The broadcast tree has height \(\mathcal{H}=L+1-\mathcal{R}_{\mathrm{group}}\). This gives \(2^{\mathcal{H}}=\Theta(n/m^4)\) bottom groups of \(\Theta(m^4)\) sites each. To count a group within \(O(m)\) layers, set the weight width to \(m_{\mathrm{rec}}=20\) bits and combine \(n_{\mathrm{rec}}=2^{20}-1\) inputs at each recursive step. Each step produces 20 weighted branches and reduces the input length by a factor of \(n_{\mathrm{rec}}\). The narrow count has depth \(O(m^{4\log_{n_{\mathrm{rec}}} 20}\log^2 m)=o(m)\) because \(20^4<n_{\mathrm{rec}}\). One width extension then suffices. Thus increasing the group size preserves logarithmic depth.

Lemma~4 and the transforms use \(O(m^4)\) gates per group, including their share of the internal stations. Lemma~2 fits the same budget. Thus one sum and its inverse each have size \(O(2^{\mathcal{H}}m^4)=O(n)\) and depth \(O(\mathcal{H}+m)=O(\log n)\). The twelve calls in Sec.~IV~A and the intervening updates, exchanges and evaluation preserve both bounds. Only the \(m\) qubits of \(W\) start clean. This completes the proof of Theorem~2.

The transform in Appendix~F uses controlled phases down to \(\pi/2^{m-1}=\Theta(1/n)\). Each sum transforms only the root and leaf words, twice each. Over all calls this gives \(O((1+2^{\mathcal{H}})m^2)=O(n/\log^2 n)\) controlled phases. This counts exact gates. Synthesizing approximations would require an error budget and a separate depth and T-count analysis.

\section{Discussion and conclusions}
With at most three neighbors per qubit, a perfect binary tree supports the same logarithmic depth as all-to-all connectivity for every symmetric Boolean function. On a nearest-neighbor chain or square grid in the same unitary model, the distance from the target to the most distant input already rules out logarithmic depth for every nonconstant function. The tree shortens these distances, but a single edge still separates each subtree from its parent. Symmetry allows the contribution of all inputs in a subtree to be summarized by their weight.

The pipeline transmits each bit of a partial sum as soon as it is ready. The block method saves space near the leaves, but the requirement that all exact weights be readable simultaneously already accounts for its clean-space cost on balanced blocks. Adding a fixed weight permutes the possible values of a borrowed word, so fixing every weight leaves the borrowed words free to vary. The single-register circuits use these changes to recover the total weight, so the simultaneous-readout bound of Sec.~III~C does not apply.

With one clean register, the Fourier construction achieves logarithmic depth by using additional borrowed qubits and exact rotations whose smallest angle decreases with input length. Its asymptotic bounds give little guidance about practical circuit sizes. For example, the direct expansion in Appendix~C for a group of \(2^{20}-1\) inputs contains \(\binom{2^{20}-2}{2^{19}}\) products for bit 19 alone. The segmented Clifford+$T$ construction retains linear size and the same clean space. Correcting partial sums at successive scales adds a factor of \(O(\log\log n)\) to its depth bound.

It remains open whether exact Clifford+$T$ circuits can achieve depth \(O(\log n)\) and size \(O(n)\) with \(m\) clean ancillas for every symmetric Boolean function on the tree. The minimum clean space required when block weights need never be available simultaneously is also unknown.

\AdditionalStatements
\begin{acknowledgments}
OpenAI Codex assisted in developing the circuits and proofs, testing finite instances and preparing the figures. The authors also used AI tools to draft and revise the manuscript.\DisclosureDetails
\end{acknowledgments}
\clearpage
\appendix
\section{Edge operations and local permutations}
Interleaving two words on a tree can take quadratically many gates in the word length. Once the operands are interleaved, addition takes only linearly many. We account for the permutation and the arithmetic separately.

\textbf{Proof of Lemma~1.} The intersection graph of subtrees of a tree is chordal~\cite{r30}. Root the tree and process the subtrees in order of increasing depth of their highest vertices, breaking ties arbitrarily. If an earlier subtree intersects the current one, both highest vertices lie on the path from the root to an intersection point. The earlier subtree therefore contains the current highest vertex. At most \(C-1\) colors are forbidden there. Assign any free color among \(C\) colors. Subtrees of one color are vertex disjoint, so their operations run in parallel. Finish all restorations before starting the next color. This gives depth at most \(C D_0\).

\textbf{Edge gates.} A SWAP costs three CNOTs. For a controlled swap, XOR the first bit into the second, toggle the first controlled by the second and the external control, then repeat the XOR. To implement a Toffoli, conjugate a three-bit sign by a Hadamard on its target. Compute each parity below with CNOTs on the operands, apply T or its inverse according to the coefficient, and undo that parity. The net phase is \(e^{i\pi abc}\).

\begin{equation}4abc=a+b+c-(a\oplus b)-(a\oplus c)-(b\oplus c)+(a\oplus b\oplus c).\end{equation}
For a fixed number of controls, the split of Barenco et al.~\cite{r26}, Lemma~7.3, uses one borrowed bit. Split the controls into two conjunctions. Toggle the bit by the first, toggle the target by the bit times the second, and repeat both steps. The borrowed contribution cancels. Recursing on smaller gates can use controls omitted by the current gate.

Route a remote gate by swapping its operands together and reversing the swaps after the gate. A CNOT between endpoints at distance \(\mathrm{dist}\) uses \(\mathrm{dist}-1\) swaps each way. For a fixed number of operands the cost is linear in the size of their connecting subtree. Include any necessary spare in this support, adjoining a site if available.

\textbf{Permutations.} On a connected tree region of \(\mathrm{verts}\) sites any fixed permutation takes fewer than \(3\mathrm{verts}\) rounds of edge matchings~\cite{r27}. Each round uses \(O(\mathrm{verts})\) swaps. Including the inverse placement gives depth \(O(\mathrm{verts})\) and size \(O(\mathrm{verts}^2)\). This bound places the words. For the arithmetic we also need an order with bounded distance between consecutive records.

Record even-depth vertices on entry to a depth-first traversal and odd-depth vertices on exit. Between consecutive records the walk takes at most three edges. On descent it reaches the next even entry within two steps, or records an odd leaf on exit. On ascent it records the next odd exit unless it turns into a sibling subtree, where a record occurs within two steps of the turn.

\textbf{Modular addition.} Interleave \(a_0,b_0,a_1,b_1,\ldots\) in this order. Use the six sweeps of Takahashi et al.~\cite{r22}, Sec.~2.2. Delete the CNOT and Toffoli targeting the overflow wire in steps 2 and 3. That wire is never read. The remaining circuit preserves the first word and adds it to the second modulo \(2^\ell\) for arbitrary \(\ell\)-bit operands, with no ancillary input. For \(\ell=1\) use a single CNOT. Reverse the list for subtraction.

\textbf{Fragment boundaries.} Each gate touches at most two consecutive bit positions. In descending step 4, XOR \(a_j\) into \(b_j\) before undoing the product from position \(j-1\) into \(a_j\). If a boundary separates these positions, complete the crossing before processing the lower fragment. In the inverse, reverse both the sweep and this local order. Bounded record distances give \(O(\ell)\) layers and gates after interleaving.

\textbf{Controlled increment.} Conditionally subtract a disjoint borrowed word, complement that word unconditionally, subtract it under the same control and undo the complement. The two subtrahends sum to \(2^\ell-1\), giving an increment when enabled and the identity otherwise. A fixed number of control bits and a spare can travel alongside the active pair by adjacent exchanges. Each sweep visits each position a bounded number of times. Retrace the movements after the sweep, keeping its data operations. With the words already interleaved this costs \(O(\ell)\) layers and gates, including the return. No helper has to start at zero.

\section{Pipeline storage and Boolean evaluation}
The root has one tick to clear its output before the next bit arrives. For counting alone it stores the bit. For Boolean evaluation it passes the bit directly to the address stream.

\textbf{History.} At each leaf a CNOT copies the input from track 0 into a zero on track 7. At internal stations, pairs 0 and 1, 2 and 3, and 4 and 5 store the left input, right input and old carry. After an even number of shifts at this station the even tracks hold the data, and after an odd number the odd tracks do (Fig.~\ref{fig:history}). Shift before taking a new triple, except on the first addition. Swap the child outputs and carry on track 6 into the three vacant head positions. Finish these transfers at all heights before writing the next outputs.

XOR the saved bits into track 7 and their three pairwise products into track 6. These are the sum and carry because the products have odd parity precisely for two or three ones. For the final emission just CNOT the carry into track 7. In reverse, erase each emission and the newly computed carry before returning the saved bits and undoing the shift. This order also restores the input at a padded leaf.

\textbf{Taking the root output.} For counting, swap each emission into cell zero of tracks 8 and 9, shifting the pair before each write after the first. After \(\mathcal{H}\) shifts bit \(j\) is in cell \(\mathcal{H}-j\). Copy the low \(m\) bits by CNOT into the corresponding zeros on track 10 and exclude this output from reversal. For Boolean evaluation swap each emission directly into the empty distribution channel on track 11. Tracks 12 through 14 hold a retained bit, a match flag and a subtree XOR. Track 15 at the root holds the arbitrary target.

Count distribution steps from the first root emission, allowing two steps per counting tick. At step \(2j+d\), stations of depth \(d\le j\) handle \(w_j\). At \(d=j\) swap it into the empty retained position. Otherwise use a CNOT to write the bit into the empty right channel, then swap the original into the empty left channel. This clears the sender and supplies both children for the next step. Simultaneous senders are two levels apart or more. Each channel was vacated before the next arrival. The two copies can be entangled, and all these gates are reversed together with the corresponding counting ticks.

\textbf{Selecting one leaf.} Set the root flag to one. Write the product of the parent flag and retained bit to the right flag and XOR the parent and right flags into the left flag. Both destinations start at zero. By induction the unique flagged path reads the address low bit first. Number leaf \(i\) by interpreting the first turn as its least significant bit. Only \(i=u\) contributes. Its contribution is the flag times \(g(i)\oplus w_{\mathcal{H}}(g(i)\oplus g(i+2^{\mathcal{H}}))\), taking out-of-domain values as zero. This also works when \(\mathcal{H}=0\), with an empty path.

XOR the two child results into each zero parent result, level by level. Only the final CNOT into \(T\) is retained. Undo this reduction, the leaf gates and the flag tree, including the root initialization, before reversing the stream. Flag propagation and reduction use linear work in the number of leaves. Distribution uses \(\sum_{d=0}^{\mathcal{H}}2^d(\mathcal{H}+1-d)=O(2^{\mathcal{H}})\) bit operations. All paths within a step have the bounded lengths of Sec.~III~A.

\textbf{Interface to the blocks.} Put \(\mathcal{H}_{\mathrm{top}}=L+1-\mathcal{R}\). At height \(h\ge1\) keep \(h+\mathcal{R}\) cells. The first \(h\) use the index prefixes of Sec.~III~A. Continue with \(\mathcal{R}\) cells in block \(\sigma\,1\,0^{h-1}\), strictly below its root. The last 1 identifies the unique station. Appendix~G separates these tracks from the leaf ports and bounds the distance across the join. A shift therefore takes constant depth even when its history extends into the block.

At height \(h\ge1\) a station takes \(h+\mathcal{R}-1\) pairs starting at tick \(h\), followed by a final carry. Blocks copy each bit of the accumulator into a vacant output for the receiving history. At the root use the storage pair for counting alone. For evaluation, stop retaining address bits after \(\mathcal{H}_{\mathrm{top}}\) levels and deposit all remaining \(\mathcal{R}\) bits in successive address positions in every block.

Keep the address, accumulator (including its extra bit), flag and result separate. A borrowed bus suffices for the 128 successive branches in each block (Appendix~D). Apply the reduction and reversal above, undoing each local evaluation before removing its address. Only \(O(\mathcal{R})\) steps need a transfer across the block boundary, including the flag and the result. Allow \(O(\mathcal{R})\) layers per such step for the local route and its return, separating the two child sides. All other steps have constant depth by Appendix~G.

\section{Counting into a borrowed word}
\textbf{Proof of Lemma~2.} We first count modulo \(2^{r+1}\) on the input sites of the index subtree. A single correction then extends the result to the requested width. The selected list excludes the target and borrowed flag. Place the narrow word, flag, terminal helper and spare within distance \(O(r)\) of the local root. For the width extension require a connected region of \(O(\ell)\) sites containing the word, flag and increment helper. Helpers need only be available during their calls and are returned before any suspended computation resumes.

\textbf{One representative.} Fix the group weight width \(m_{\mathrm{rec}}\ge2\) and group \(n_{\mathrm{rec}}=2^{m_{\mathrm{rec}}}-1\) bits. XOR the first bit into the other \(n_{\mathrm{rec}}-1\) bits, obtaining a string \(z\) on those wires. For first bit zero the original weight is \(|z|\). For first bit one it is \(n_{\mathrm{rec}}-|z|\), the bitwise complement in \(m_{\mathrm{rec}}\) bits. XORing bit \(j\) of \(|z|\) into the first wire therefore leaves precisely bit \(j\) of the original weight there. Keep the other wires in their transformed state until the representative has been used.

To compute that bit, expand \((1+u)^{|z|}\) over the binary field. Each one in position \(j\) of the exponent contributes a factor \(1+u^{2^j}\). Uniqueness of binary expansion identifies the coefficient of \(u^{2^j}\) with the desired bit. Equivalently, XOR the products over subsets of \(2^j\) positions of \(z\). This is a fixed circuit for fixed \(m_{\mathrm{rec}}\). For triples the outputs are parity and majority. Larger products needing a spare in Appendix~A can borrow an unused member of the same group since \(2^{m_{\mathrm{rec}}-1}<n_{\mathrm{rec}}-1\) for \(m_{\mathrm{rec}}>2\).

\textbf{Recursion.} Use the base-\(n_{\mathrm{rec}}\) expansion of the list length to split its depth-first order into consecutive runs of power-of-\(n_{\mathrm{rec}}\) length. Process these runs in sequence, each starting at \(j_{\mathrm{word}}=0\). An empty list does nothing. A singleton controls an increment of the suffix starting at \(j_{\mathrm{word}}\). Skip any call whose offset is beyond the word. For a longer run, take each weight bit \(j_{\mathrm{group}}\) in turn. Form one representative per group in parallel, recurse on the representatives at offset \(j_{\mathrm{word}}+j_{\mathrm{group}}\), then reverse only the gates that formed them.

Inductively the recursive call restores its list, so each inverse sees exactly the representative it produced. If group \(i\) has weight \(w_i\), branch \(j\) contributes \(2^{j_{\mathrm{word}}+j}(w_i)_j\) from this group. Summing the branches gives \(2^{j_{\mathrm{word}}}w_i\) modulo the target capacity. Truncated branches have zero residue. Only the target retains a change, with no stack of initialized representatives.

\textbf{Cost on the input tree.} Write \(t=2^r-1\) for its capacity. In Sec.~III~B, \(r=\mathcal{R}_{\mathrm{sub}}\). At input height \(h\) in the grouping tree, one group spans \(n_{\mathrm{rec}}^{h+1}\) original entries. Representatives remain at first positions. Descendants of an edge therefore occupy an interval even in the restricted list. Only the two groups straddling its ends can use the edge (Fig.~\ref{fig:triples}). At most six nontrivial connecting subtrees meet at a vertex. Lemma~1 gives depth \(O(r)\) for a round, since each group needs a fixed number of paths of length \(O(r)\).

For the size bound, count all runs together before multiplying by the number of branches. At index depth \(d_{\mathrm{sub}}\), each group meets only a bounded number of edges, one per path to a member. The total use is \(O(\min(2^{d_{\mathrm{sub}}},t/n_{\mathrm{rec}}^{h+1}))\). Up to depth \(\lfloor\log_2(t/n_{\mathrm{rec}}^{h+1})\rfloor\) the first bound sums geometrically. Only \(O(h+1)\) deeper levels remain. There are at most \(m_{\mathrm{rec}}^h\) preceding branch choices, and a constant number of forward and reverse rounds per choice. Thus the grouping gates total

\begin{equation}O\left(t\sum_{h\ge0}(h+1)(m_{\mathrm{rec}}/n_{\mathrm{rec}})^h\right)=O(t).\end{equation}
A run of length \(n_{\mathrm{rec}}^h\) makes at most \(m_{\mathrm{rec}}^h\) terminal calls and has \(O(m_{\mathrm{rec}}^h)\) recursion nodes. There are at most \(n_{\mathrm{rec}}-1\) runs of each length. The geometric sum is \(O(t^{\log_{n_{\mathrm{rec}}} m_{\mathrm{rec}}})\). Each terminal increment uses \(O(r)\) gates before routing. Borrow a helper from sites other than its control, target and flag, returning it before any suspended operation resumes. Routing each gate separately costs \(O(r^2)\) gates and layers per terminal call. Including internal rounds, the depth is \(O(t^{\log_{n_{\mathrm{rec}}} m_{\mathrm{rec}}}r^2)\). The terminal gate count is \(O(t)\) since \(\log_{n_{\mathrm{rec}}} m_{\mathrm{rec}}<1\).

\textbf{Width extension.} Let \(F\) translate the low word \(s\) to \(s'=(s+w)\bmod 2^{r+1}\), where \(0\le w\le 2^r\). A carry occurs exactly when \(s_r=1\) and \(s'_r=0\). Let \(P\) XOR the top bit of the low word into a borrowed flag with arbitrary initial value \(\delta\), let \(C\) complement the high word under that flag, and let \(\mathrm{Inc}\) add one modulo the high word capacity. Write \(\delta'=\delta\oplus s_r\oplus s'_r\) for the flag value after the first \(P,F,P\). Execute, in time order,

\begin{equation}\begin{aligned}&C\to P\to F\to P\to \mathrm{Inc}^{\delta'(1-s'_r)}\to F^{-1}\\&\quad\to P\to F\to P\to \mathrm{Inc}^{-\delta(1-s'_r)}\to C.\end{aligned}\end{equation}
Each exponent uses the current flag and the top bit of the low word as controls. The intervening steps \(F^{-1}\to P\to F\to P\) restore the flag from \(\delta'\) to \(\delta\) while leaving \(s'\) in place. If \(s'_r=1\), both updates are disabled. If both top bits are zero, the updates cancel. The remaining case is a fall. Starting below half capacity cannot cause a wrap, and any wrap ends strictly below half capacity. Thus a fall is necessary and sufficient, even at \(w=2^r\).

On a fall, \(\delta=0\) gives one increment. For \(\delta=1\) we obtain one decrement between two complements, again an increment because bitwise complement sends any value to minus that value minus one modulo the capacity. The helper returns after each update. Skip the correction for an empty high part. Outside the stated range, a wrap need not change the top bit from one to zero. Adding 5 to 3 modulo 8 is one example. For a full word in a connected region of size linear in its width, interleave it with the helper once per correction by Appendix~A. The extra depth is linear and the gate count at most quadratic in the width, apart from the three narrow calls.

\textbf{Two passes in a block.} Suppress the subtree index on \(B_{\mathrm{rec}},B_{\mathrm{inc}},B_{\mathrm{aux}}\). Each has width \(\mathcal{R}+1\). Require these words, the flag and the local helpers in a connected neighborhood of \(O(\mathcal{R})\) sites at the small-tree root. In the first pass count just the inputs on \(B_{\mathrm{rec}}\) and the flag, plus the assigned upper input if present. Increment \(B_{\mathrm{inc}}\) with \(B_{\mathrm{aux}}\) as helper. One interleaving suffices for all \(O(\mathcal{R})\) local controls, each brought to the word and returned in \(O(\mathcal{R})\) layers and gates by a sweep.

Write \(d=\mathcal{R}-\mathcal{R}_{\mathrm{sub}}\) for the depth of the small-tree roots in this block. An input above them at path \(v\) controls an increment at \(v10^{d-|v|-1}\) from its original site. Every traversed edge has a lower endpoint whose last 1 identifies \(v\). Thus the paths share no edges and have bounded vertex congestion. Even routing each of \(O(\mathcal{R})\) interactions out and back separately costs only \(O(\mathcal{R}^2)\) layers and gates per assigned bit. The small-tree root is never exchanged with that bit.

After the first pass restores its words, count all remaining small-tree inputs, including any on \(B_{\mathrm{inc}},B_{\mathrm{aux}}\). Use \(B_{\mathrm{rec}}\) and the flag for the narrow count and width extension. Helpers that overlap this second list are touched only in restored subroutines, never while their data are needed as controls. Here the increment is strictly below \(2^{\mathcal{R}_{\mathrm{sub}}}\). The two lists partition the inputs even if some reserved sites carry no input.

\textbf{Combining the words.} In each pass merge pairs into their left words. Supply the right word first and the left word second to Appendix~A. The two root neighborhoods and their joining path have \(O(\mathcal{R})\) sites in total. Interleave, add and undo the permutation. The right word is preserved, so reversing this procedure later recovers the left word. Pairs occupy disjoint subtrees at a given level. There are \(\mathcal{R}-\mathcal{R}_{\mathrm{sub}}\) levels of depth \(O(\mathcal{R})\) and fewer pairs than small trees, at \(O(\mathcal{R}^2)\) gates each.

The surviving word and the block accumulator are at distance \(O(\mathcal{R})\). Even routing each gate of their addition separately takes \(O(\mathcal{R}^2)\) gates and layers. Restore the merge before changing any summand. Only the accumulator is initialized, once before the two passes.

\section{Three batches and a moving address}
{\interlinepenalty=10000
Each batch in Sec.~IV~A borrows some input sites while counting the inputs on other sites and restores them before the next batch. The query can also disturb data away from the selected path, and must restore them before inverse counting. It suffices to prove both claims on basis states. At the boundaries of these operations the circuits act as permutations with no residual phase, so the proofs extend to inputs entangled with other registers.
\par}
\textbf{Local count.} Write \(\mathcal{R}_{\mathrm{group}}=\lceil\alpha\log_2(L+1)\rceil\) and \(\mathcal{H}=L+1-\mathcal{R}_{\mathrm{group}}\). Take \((\alpha,m_{\mathrm{rec}})=(2,5)\) for the segmented sum and \((\alpha,m_{\mathrm{rec}})=(4,20)\) for the Fourier sum. With \(n_{\mathrm{rec}}=2^{m_{\mathrm{rec}}}-1\), both choices satisfy \(m_{\mathrm{rec}}^\alpha<n_{\mathrm{rec}}\). Applying Appendix~C with \(r=\mathcal{R}_{\mathrm{group}}\) gives each bottom group a narrow counting circuit of depth \(O(m^{\alpha\log_{n_{\mathrm{rec}}} m_{\mathrm{rec}}}\log^2 m)=o(m)\) and size \(O(2^{\mathcal{R}_{\mathrm{group}}})\). The active word has width \(L+1\) or \(m\), respectively, at least \(\mathcal{R}_{\mathrm{group}}+1\) for sufficiently large inputs. Fewer than \(2^{\mathcal{R}_{\mathrm{group}}}\) inputs contribute, so a single width extension suffices. With word, flag and helpers in a connected region of \(O(m)\) sites it adds \(O(m)\) depth and \(O(m^2)\) gates, including rearrangement.

\textbf{Borrowing across batches.} Reserve two disjoint sets away from the group root, each containing a word and a flag. In \(I_0\) use the second set and count every group input outside it. In \(I_1\) use the first set and count only inputs in the second. Membership refers to the original sites. Before switching sets, finish all four operations of Sec.~IV~A. Within a batch the two sums must use the same leaf words and the same internal summands. The local update must fix the latter and \(W\) at its boundary. A temporary helper can carry input data since its state is returned before the next sum.

\textbf{A fixed leaf port.} At each leaf the summation circuit always reads from the sites reserved for the second word. In \(I_1\) let \(P\) swap the two reserve words in every group. Replace each call, forward or inverse, by \(P\,U_\Sigma^{\pm1}P\). The circuit thus reads the first word through the fixed port and returns the second word unchanged. Neither flag moves. The update \(V\) and its inverse act in the original placement. For example, with first word zero and second word one, exchanging them for the entire batch and reading the original second word sites would miss that one. Each permutation costs \(O(m)\) layers and \(O(m^2)\) gates per group by Appendices A and G.

In \(I_2\) exchange each upper input at path \(v\) with the group root at \(v10^{\mathcal{H}-|v|-1}\) before \(U_\Sigma^{-1}\). Use the second set again and count only the incoming bit, skipping unmatched groups. Exchange back after \(V^{-1}\). A displaced input at a group root was already counted in \(I_0\). Even if an internal summand changes during the exchange, both sums see its exchanged value. As in Appendix~C the last 1 identifies the source along every edge. The paths are edge disjoint and have bounded vertex congestion. Each endpoint swap and return costs linear work in its path length. Their lengths sum to at most the number of upper edges, giving \(O(2^{\mathcal{H}})\) gates and \(O(\mathcal{H})\) depth.

Together the \(2^{\mathcal{H}}\) groups spend \(O(2^{\mathcal{H}}2^{\mathcal{R}_{\mathrm{group}}})=O(n)\) gates and \(O(m)\) layers on updates and port exchanges, including inverses. Each group's capacity is at least quadratic in \(m\). Each batch restores every register except \(W\), so the next batch operates on the same input assignment.

\textbf{Routed query.} In Sec.~IV~A use \(a_{\mathrm{query}}=\min(m,L+1-7)\) low bits for the path. In Sec.~III~B use \(a_{\mathrm{query}}=\mathcal{R}-7\) low bits of the local address \(v\). The remaining at most seven bits select a branch. For each branch compile a flip at each leaf where its function value is one, with zero extension. Keep the selectors, any block flag and the output distinct from the route. Using the indices of Appendix~G, at path \(\sigma\) place a nonroot channel at \(10000\sigma0\) and a nonleaf switch at \(10000\sigma1\). The maximum index depth \(5+a_{\mathrm{query}}+1\) is at most \(L\) or \(\mathcal{R}-1\), respectively. Nearby logical levels have bounded physical separation. The root channel is the head of the incoming rail.

Use the timing of Ref.~\cite{r4}, Eq. (B3). Order the path bits from most to least significant and put bus \(B\) last. Item \(j\) crosses level \(d<j\) at tick \(2j+d\) by complementary controlled swaps to the two children. At \(3j\) for \(j<a_{\mathrm{query}}\), exchange the channels and switches at level \(j\). The next item uses those switches at \(3j+2\). Simultaneous crossings are separated by at least two levels. The bus stops at the leaves.

Advance the rail of Sec.~IV~A once after each root event except the bus event. The two swap layers put old \(P_{\kappa+1}\) in \(P_\kappa\) without requiring the return rail to be zero. The loaded low bits and the bus each reach the head once. In a block swap the head with each successive loaded position in turn, ending with the bus. Both versions start with the first path bit at the head. Include all such movements in the route \(R\) and reverse them in reverse order. The initial loading permutation is undone after the pair of queries.

\textbf{Prefix invariant.} At tick \(2j+d\), just before item \(j\) crosses level \(d<j\), it occupies the channel selected by the first \(d\) path bits. At depth zero this is the next rail item. For \(d>0\) it arrived one tick earlier. The switch at its channel has held bit \(d\) since tick \(3d\), strictly before this crossing. The two complementary swaps therefore send the item to the selected child, displacing arbitrary data. No other simultaneous event touches that child, and no later item reaches it before the next step. At depth \(j\) a path bit is deposited in its switch, establishing the next prefix. The bus reaches exactly the addressed leaf once all the path bits are in place. The argument does not constrain the contents of any other channel.

\textbf{Reversing the route.} The circuit writes each switch once. After that write it is used only as a control and the compiled leaf flips \(X_g\) touch no switch. Reverse the route from the end. Each controlled exchange sees its forward control because all its uses are undone before reversing the switch deposit. Thus the same basis-state permutation of wires is retraced. The parked address bits return intact. Only the flip at the addressed leaf follows the bus home. Hence \(\mathrm{Query}=R^{-1}X_g R\) sends \(b\) to \(b\oplus q\), where \(q\) is the selected branch value.

Flips at other leaves can change borrowed data away from the selected path. The query is nevertheless an involution, since \(\mathrm{Query}^2=I\) follows from \(X_g^2=I\). After each call we XOR the bus into a separate output under the same selector and, where applicable, the block flag. These gates leave all query operands intact. The two XORs contribute \((b\oplus q)\oplus b=q\) on a match and zero otherwise. For the matching branch of the selected block or of the whole tree, \(q=g(w)\). Even on a mismatch the second call restores the off-path data.

Each node at depth \(d<a_{\mathrm{query}}\) stores once and routes \(a_{\mathrm{query}}-d\) items. Count all nodes, including those off the selected path. With bounded-length head connections, Lemma~1 gives constant depth per internal tick. The number of node operations is

\begin{equation}\sum_{d<a_{\mathrm{query}}}2^d(1+a_{\mathrm{query}}-d)=O(2^{a_{\mathrm{query}}}).\end{equation}
Indeed, factoring out \(2^{a_{\mathrm{query}}}\) leaves a partial sum of a convergent series with terms \((1+j)2^{-j}\). The leaf flips also fit this bound. With adjacent rail cells and a loading region of \(O(m)\) sites, the whole-tree query adds \(O(m^2)\) rail gates in \(O(m)\) depth. In a block, individual deliveries add \(O(\mathcal{R}^2)\) gates and layers. At most 128 branches, each queried twice, preserve these orders. No clean routing qubits are required.

\section{Carry detection with a conditionally clean guard}
At a split in Sec.~IV~C the updated low half is \(W'=(W_0+S_0)\bmod 2^{2\ell_{\mathrm{col}}t}\), where \(2\ell_{\mathrm{col}}\) is the digit width and all \(t\) low digits are complete. We must implement \(d\mapsto d\oplus[W'<S_0]\) for either initial value of \(d\), restoring \(W'\), the rows and all work qubits. No register holds \(S_0\).

\textbf{Access to a digit.} Choose \(\ell_{\mathrm{col}}=2^{\lceil(3/4)\log_2 m\rceil}\), \(a=\lceil\log_2 m\rceil\) and \(\ell_{\mathrm{sum}}=\ell_{\mathrm{col}}+a\). Renumber the columns of the current parity interval from zero. Each digit \(s_i\) sums at most \(m\) fragments of at most \(\ell_{\mathrm{col}}\) bits, so \(s_i<2^{\ell_{\mathrm{sum}}}\). Write \(J_i\) for translation by \(s_i\) modulo \(2^\ell\) on a target of width \(1\le\ell\le 2\ell_{\mathrm{col}}+1\).

Use a height-\(a\) station tree with borrowed \(\ell\)-bit words disjoint from the fragments and target. Subtract their sum from the target, add each fragment to its leaf word, add the new sum to the target and undo the leaf updates. Each sum uses Sec.~IV~B followed by its inverse after the root transfer. Thus both sums see the same internal words. Leaf wraparounds are multiples of \(2^\ell\), so the net change is \(s_i\bmod 2^\ell\). Missing rows contribute nothing. Truncate long fragments and cancel padding on short ones as in Sec.~IV~B.

In the bounds of Sec.~IV~B, set \(\mathcal{H}=a\) and \(\ell_{\mathrm{word}}=\ell\). Since \(a+\ell=O(\ell_{\mathrm{col}})\) and \(2^a<2m\), a translation takes \(O(\ell_{\mathrm{col}}\log \ell_{\mathrm{col}})\) layers and \(O(m\ell_{\mathrm{col}}^2)\) gates, including parallel leaf updates. A one-digit interval needs only this translation at its actual width, even if \(\ell=1\). This is the base case of the merge recursion.

\textbf{Guard bits.} The leading digit of the addend fits in \(\ell_{\mathrm{sum}}\) bits. Hence \(S_0=\sum_{i=0}^{t-1}2^{2\ell_{\mathrm{col}}i}s_i<2^{2\ell_{\mathrm{col}}(t-1)+\ell_{\mathrm{sum}}}\). The top \(2\ell_{\mathrm{col}}-\ell_{\mathrm{sum}}\) bits of \(W'\) form the guard \(G\). If \(G\ne0\), then \(W'>S_0\). On the branch \(G=0\) both operands have zeros in these positions. Compare just the remaining digits, using \(\ell_{\mathrm{sum}}\) ordinary bits at the top and \(2\ell_{\mathrm{col}}\) at every lower digit. The guard positions are now available for flags on this branch. Both branches execute the same circuit.

\textbf{Local comparisons when the guard is zero.} Let \(W'_i\) be the ordinary part of digit \(i\), of width \(\ell\). Extend it by one high bit \(C_i\) from the guard and apply \(J_i^{-1}\) on \(\ell+1\) bits. Since \(-2^\ell<W'_i-s_i<2^\ell\), the new high bit is \(C_i=[W'_i<s_i]\). The low bits vanish exactly for equality. For \(i\ge1\) toggle a separate guard bit \(E_i\) on this zero test. Digit zero has no incoming borrow and needs no equality test.

\textbf{Propagating the borrow in place.} The outgoing borrow at digit zero is already \(C_0\). Apply the controlled ladder of Ref.~\cite{r21}, Eq. (2), in increasing order with the equality bits as controls.

\begin{equation}C_i\ \leftarrow\ C_i\oplus E_i C_{i-1},\qquad 1\le i<t.\end{equation}
At this gate \(C_{i-1}\) is the borrow from all lower digits and \(C_i\) still holds the local comparison. Unequal digits keep their local result. For equal digits \(C_i\) starts at zero and takes the incoming borrow. Hence \(C_{t-1}=[W'<S_0]\), also for \(t=1\) when no gate is needed. After using this bit, run the same gates in decreasing order. This recovers the original high bits of the differences before any subtraction is undone.

For \(t=3\), \(W'=0\) and \(S_0=1\), propagation takes the borrows from \((1,0,0)\) to \((1,1,1)\), lowest first. Undoing the lower gate first would leave \((1,0,1)\), corrupting the top subtraction.

Only \(2t-1\) guard positions are used, one per digit for the borrow and one per digit above zero for equality. For sufficiently large \(m\) they fit since \(t\le n_{\mathrm{col}}=\lceil m/\ell_{\mathrm{col}}\rceil=O(m^{1/4})\) and \(2\ell_{\mathrm{col}}-\ell_{\mathrm{sum}}=\ell_{\mathrm{col}}-a=\Theta(m^{3/4})\). No flag requires an independently initialized qubit.

\textbf{Zero tests.} Complement the tested bits, apply a multiply controlled flip and restore the complements. Use the dirty ladder of Ref.~\cite{r26}, Lemma~7.2, for three or more controls. XOR the first two controls' product into the first rung. Each subsequent rung gains the preceding rung times the next control. Toggle the target by the final rung times the last control and reverse the rung updates. Repeat with the first update and its undo omitted. The difference propagates the full product while all contributions from the unknown rungs cancel. One or two controls require only a CNOT or Toffoli.

\textbf{Moving the flags.} Swap the selected guard bits into private slots at the column heads. Run the subtractions and equality tests in parallel across columns. Swap back to gather the flags and restore the displaced slot contents. Leave the ordinary differences in place. After reversing the chain, redistribute the flags, undo the zero tests, undo the subtractions and swap back.

An \(\ell\)-bit zero test needs \(\max(0,\ell-2)\) borrowed ladder bits separate from live data and flags. Interleaving gives depth \(O(\ell)\). In the order \(C_0,E_1,C_1,\ldots,E_{t-1},C_{t-1}\) each Toffoli spans three consecutive positions. Both sweeps take \(O(t)\) layers in total. Appendix~F counts permutations and waiting periods.

\textbf{Canceling the nonzero branch.} For \(G\ne0\) the same gates are reversible, but their provisional result \(p\) in \(C_{t-1}\) may be wrong. Let \(\mathcal{T}\) toggle a borrowed bit \(e\) on the original test \(G=0\). Let \(K\) compute \(p\), XOR \(ep\) into a distinct borrowed bit \(d\), then undo the computation of \(p\). Computing \(p\) excludes \(e,d\) and the high half. Execute \(\mathcal{T},K,\mathcal{T},K\) in time order. Each \(K\) restores the digits, guard and work qubits. Thus both tests see the original guard and both computations give the same \(p\). The net XOR into \(d\) is

\begin{equation}(e\oplus [G=0])p\oplus ep=[G=0]p.\end{equation}
The order matters even for one digit. Take \(W'=0\) and \(S_0=1\). The guard starts at zero, but subtraction sets its borrowed position \(C_0\) to one. Testing the guard at that point would suppress a required carry.

Thus \(d\) gains the carry and \(e\) is restored. This exact basis permutation extends by linearity to entangled inputs. Neither call in the complement and increment sequence of Sec.~IV~C reads the high half. The second restores \(d\), leaving just the required increment modulo the high half's capacity, even at width one. Reversing the merge subtracts.

\section{Scheduling the broadcast and the Fourier transform}
In Fig.~\ref{fig:broadcast}, bits travel down the broadcast tree, controls move along rows and column sums supply the translations used in Appendix~E. These operations differ in how long they occupy a site. A route for a single gate becomes available as soon as its intermediate qubits have been restored. A control that waits between ticks keeps its slot until the return sweep.

Represent each station by a head with a fixed number of tracks attached, one site per track position. Simultaneously occupied positions must be distinct. Assume bounded physical distance between neighboring heads, between a head and its first positions, and between consecutive positions on a track. A matching on this auxiliary tree then costs constant physical depth by Lemma~1. Each short route through a vertex has a distinct endpoint in its bounded neighborhood. This also simulates each layer of an Appendix~A permutation on a connected part of the auxiliary tree. In particular, Sec.~IV~B can use this simulation before any broadcast is constructed.

\textbf{XOR broadcast.} For bit \(q_j\), first XOR parents into children in decreasing edge depth from \(\mathcal{H}\) to 2. A parent sends its old bit before receiving anything. Now sweep from depth 1 to \(\mathcal{H}\). A child of the root gains \(q_j\) directly. Inductively, every deeper child receives its parent's old bit in the first pass and that bit XORed with \(q_j\) in the second. Thus each leaf gains \(q_j\). Invert the gates of both passes on internal edges alone, in reverse order. Omitting leaf operations is valid because the leaves were only targets. This restores every internal bit and includes the case \(\mathcal{H}=1\) with an empty first pass.

\textbf{Two positions per station.} Number ticks separately in each pass. Bit \(j\) crosses edges of depth \(d\) at \(j+\mathcal{H}-d\) in the first pass and \(j+d-1\) in the second. At a station of depth \(d\), let step \(s\) of its window expose indices \(s-1,s\) for \(0\le s\le m\). In the first pass take \(s\) equal to the tick minus \(\mathcal{H}-d-1\). Receive into the first position and send from the second. In the second pass subtract \(d-1\) from the tick instead. Receive into the second position and send from the first. Ignore missing edges, excluded depths and indices outside the word.

Put arbitrary sentinels at the two ends. A boundary station whose first window step precedes tick zero can advance once during setup. Between successive steps, advance by the rail swaps of Appendix~D once all transfers at the current step are complete. There is no advance after the last step. Undo all advances at the end of the pass, retaining the XORs. To restore the internal words, reverse the full schedule of both passes, keeping the movements but omitting the XORs into leaves.

Separate each tick by depth parity and child side, then advance the windows. Each substep has disjoint operands. The short routes above give constant depth including returns. A station shifts \(O(m)\) qubits on each of \(O(m)\) active ticks. The entire tree therefore uses \(O(2^{\mathcal{H}} m^2)\) gates in \(O(\mathcal{H}+m)\) layers. Keep the leaf controls available for the second broadcast in Sec.~IV~C. A controlled row sweep between the two broadcasts must return each control to its packet position.

\textbf{Horizontal sweeps.} Connect the ordered columns by a binary tree, with a row tree under each column. Group consecutive rows into batches of at most \(\ell_{\mathrm{col}}\). In the order of a sweep, batch \(i_{\mathrm{batch}}\) works in column \(i_{\mathrm{col}}\) at tick \(i_{\mathrm{col}}+i_{\mathrm{batch}}\). First complete the local fragment gates in parallel across rows. For each row bring the few bits needed at the outgoing boundary to the head of its fragment. Bring the corresponding bits of the next fragment to its head as well. In a separate substep, permute these operands together, apply the boundary gates and undo the permutation. The read-only control then moves by exchange into a private slot in the next column.

For row \(R_j\), restrict the two controlled subtractions of Appendix~A to the suffix beginning at bit \(j\), using a distinct borrowed helper suffix per row. Reverse the adder gate order for subtraction. Traverse each sweep in its prescribed direction, completing a gate that spans two fragments before continuing inside the second. If the order is reversed, reverse the order of gates within a bit position as well. Ignore positions outside the suffix, even in a partial fragment. Complementing the helper and restoring it each take one more sweep. The number of sweeps is independent of \(m\).

\textbf{Cost of one crossing.} For \(s\) consecutive leaves of a perfect tree of height \(a\), at most \(2+s/2^h\) ancestors at height \(h\) meet their interval. Only the two end ranges can be partially covered. Summing gives \(O(s+a)\) vertices, and selecting every other leaf at most doubles the span. Thus two sets of at most \(\ell_{\mathrm{col}}\) consecutive row heads and the path between their columns use \(O(\ell_{\mathrm{col}}+\log m)\) sites. Moving the few boundary bits to each head takes \(O(\ell_{\mathrm{col}})\) layers in parallel. The permutation at the heads also takes \(O(\ell_{\mathrm{col}})\) layers by Appendix~A. No entire row of fragments has to cross the column boundary.

At one tick each boundary carries at most one batch. An edge of the column tree separates an interval from its complement, so only the two boundaries of that interval can cross it. Within a column at most two neighboring transfers meet. Bounded degree gives constant vertex congestion. Color these transfers for this tick, including their return permutations. A waiting control and the values displaced by its travel retain their own slots across ticks. Any transit through such a slot must restore it before the owner resumes. After the sweep retrace just the control exchanges in reverse tick order. Since data operations read the controls and act on other wires, the data updates remain.

There are at most \(n_{\mathrm{col}}\) batches and fewer than \(2n_{\mathrm{col}}\) ticks per sweep. At \(O(\ell_{\mathrm{col}})\) layers per tick the depth is \(O(m)\). Charge \(O(\ell_{\mathrm{col}}^2)\) gates to each fragment and each batch crossing, including the return. There are \(mn_{\mathrm{col}}\) fragments and at most \(n_{\mathrm{col}}^2\) crossings. Initial and final positioning adds \(O(m^2)\) gates. This gives the row bound in Sec.~IV~C.

\textbf{Merges with waiting periods.} At a fixed level of the balanced subdivision, reserve the connecting subtree of each digit interval from its first permutation to its last restoring swap, including idle layers. The intervals are disjoint in the active parity order. At most two cross either end of a descendant range in total, and the row trees are private to their columns. Thus the whole reservations have bounded vertex congestion. Apply Lemma~1 to these complete operations, finishing one color before the next. Coloring only the gates at each tick would not protect a flag left at a column head during a subtraction.

For an interval of \(\ell\) digits the leading guard, the column heads and their paths need \(O(\ell_{\mathrm{col}}+\ell+\log m)\) sites. The high word, its helper and their paths need \(O(\ell\cdot \ell_{\mathrm{col}}+\log m)\). Appendix~A covers positioning, tests and the controlled increment together with Appendix~E. A constant number of parallel rounds of column translations gives depth \(O(\ell\cdot \ell_{\mathrm{col}}+\ell_{\mathrm{col}}\log \ell_{\mathrm{col}})\) per merge. Each column participates a bounded number of times per level, for \(O(n_{\mathrm{col}}m\ell_{\mathrm{col}}^2\log(n_{\mathrm{col}}+1))\) gates altogether.

The remaining permutations and scans cost \(O((\ell\cdot \ell_{\mathrm{col}})^2)\) gates per merge since \(\ell_{\mathrm{col}}\) dominates \(\log m\). At subdivision depth \(d\) the lengths sum to at most \(n_{\mathrm{col}}\) and the maximum is at most \(\lceil n_{\mathrm{col}}/2^d\rceil\). Summing the squared lengths gives \(O(n_{\mathrm{col}}^2)\) over all levels and hence \(O(m^2)\) gates. Row sweeps and column sums may use the same fragments in succession. A stored value needed in the next phase must survive the current phase or be restored before the change of use.

\textbf{Interfaces.} A fixed permutation brings \(W\) to the broadcast head and returns it after the sum. During evaluation keep the target and selectors separate from both rails. With \(O(m)\)-site loading regions the transfers take \(O(m)\) layers and \(O(m^2)\) gates per branch. The \(O(2^{a_{\mathrm{query}}})\) internal query gates are counted in Appendix~D. That argument returns all borrowed inputs before inverse counting, independently of the broadcast.

At each leaf, a row tree and its connecting path allow the \(m\) controls to reach the row heads of the starting column in a region of \(O(m)\) sites. Use the opposite end for a reverse sweep. Distribute \(B_v\) over the digit tracks for each parity pass and undo this placement afterward. The column tree and the digit tracks also occupy \(O(m)\) sites. A fixed number of such permutations fits the preceding depth and size bounds.

\textbf{Fourier order.} For a linear-depth nearest-neighbor transform~\cite{r29}, place bit \(m-1-i\) initially at position \(i\), numbered from zero. Apply a Hadamard to that qubit at time \(2i\). At time \(i+j\) for \(i<j\), apply a controlled phase of angle \(\pi/2^{j-i}\) to the pair with those initial positions and then swap it. The first qubit has already moved left \(i\) times and right \(j-i-1\) times. The second has moved left \(i\) times. Hence their positions are \(j-i-1,j-i\). Equal-time pairs are disjoint and miss the qubit undergoing a Hadamard.

Since \(2i<i+j<2j\), each phase acts after the earlier Hadamard and before the later one. For an input integer \(z\), the relative phase on the qubit initially at \(i\) is therefore \(2\pi z/2^{m-i}\) modulo \(2\pi\). Reversal places it in output bit \(i\) when positions are read most significant first. For output label \(u\), the selected angles sum to \(2\pi uz/N\) modulo a full turn. The amplitude has magnitude \(1/\sqrt N\). This is the positive transform of Sec.~IV~D. Reverse the schedule and negate the angles for its inverse. Each of \(2m-1\) times costs constant depth on adjacent track positions, giving \(O(m^2)\) gates per word and \(O(m)\) depth on disjoint word tracks.

\section{Embedding the schedules in one perfect binary tree}
\textbf{Lemma~5 (placement).} For all sufficiently large \(n\), each of the three circuits of Theorems 1 and 2 admits a fixed assignment on a perfect binary tree of height \(L+7\), where \(L=\lceil\log_2 n\rceil\). Each assignment supports all stages of that circuit, including their reversals, within the stated bounds.

\textbf{Proof.} Use a perfect tree of height \(L\) as an index. For a vertex with binary path \(u\) and a tag \(0\le\tau_{\mathrm{site}}<128\), use the physical path \(u\,\mathrm{bin}_7(\tau_{\mathrm{site}})\). Deleting the last seven bits recovers the index vertex, even when it is the root. All addresses are distinct. If two indices are at distance \(d\), the physical distance is at most \(d+14\). In particular, tags at one index denote different qubits near one another. They need no common initialization.

For general rearrangements, link the tag-127 sites along the index tree and attach the other tags at each vertex as leaves. Any connected set of \(s\) index vertices then supports an auxiliary tree of at most \(128s\) sites, with all edges of bounded physical length. For a station operation we can instead link its head directly to the next head and to paths of track positions. These edges will also have bounded length. In either description, simulate one matching at a time. Short routes with distinct endpoints have bounded vertex congestion by Sec.~III~A. Lemma~1 adds only constant depth per layer and constant size per gate. An intermediate physical site, even one storing a waiting operand, is restored within the routed gate. A permutation that moves such an operand deliberately must be undone before its next use. We use separate substeps for local rearrangements, transfers and changes between these connections. Disjoint auxiliary operations may share physical transit vertices only through this layer-by-layer simulation.

\textbf{Short tracks and long tracks.} To place \(s\) positions below a specified root, take the first \(s\) vertices in breadth-first order including that root, then list this connected tree in the traversal order of Appendix~A. The list starts at the root, consecutive indices are at distance at most three, and its height is \(\lfloor\log_2 s\rfloor\). Use one tag along the list. Parallel tracks can follow the same list with different tags.

For internal stations of a perfect station tree use one tag per track type throughout the tree. Start the track at station \(\sigma\) of height \(h>0\) with indices \(\sigma1 0^\kappa\) for \(0\le\kappa<h\), stopping early if full. The last 1 identifies the owner. The last possible index is a station-tree leaf. Continue there with the preceding list, omitting its root and using as many further entries as needed. The first new index is within three edges of the join. Different owners reach different leaves and all added positions are strictly below the station tree. Thus one tag suffices for all tracks of a type, including the tails. A head at index \(\sigma\) is one index edge from the first position. Leaf stations have their own tags and start their lists locally.

Use tag 0 for input sites. Allocate tags 1--15 to local helpers, 16--31 to internal station tracks, 32--47 to leaf or root interfaces and 48--63 to queries. For the Fourier circuit also use 64--79 for digit operations, 80--95 for internal column sums and 96--111 for row leaves. In each range use a distinct tag for each listed track or single bit at a common index. Use tag 112 for station heads, 113 for internal nodes of the column tree and 114 for the row trees. These are address ranges. Only sites actually used for a zero-initialized role require preparation.

\textbf{Block method.} Distribute the inputs as evenly as possible over the \(\mathcal{P}\) index blocks. Their total capacity is \(2^{L+1}-\mathcal{P}\ge n\) for large \(n\). Within each block choose the first available vertices in breadth-first order. In each small tree take the first \(3(\mathcal{R}+1)+1\) tag-0 positions for the three words and flag of Appendix~C, whether or not all carry inputs. They fit since the small tree has at least \(\mathcal{R}^2-1\) vertices. In the first pass use \(B_{\mathrm{aux},i}\) as in Appendix~C. In the second use a separate helper as long as the target. Give this helper and a spare parallel lists at the local root. For a terminal increment only the narrow prefix is needed. All these positions and their paths fit in a connected region of \(O(\mathcal{R})\) sites.

The two passes read exactly the lists of Appendix~C at their original positions. Use the tag-0 copy of the index tree for grouping. Its edge matchings have the simulation just proved. For a remote control or a merge, extend the connecting paths by the local neighborhoods at their ends. The external paths enter distinct small trees and have bounded congestion above them. Merges at one level stay in disjoint index subtrees. Thus no extra factor in depth or size occurs. Restore the old or new merge before the next local update. The three words and flag are returned before the upper pipeline starts.

Use tags \(16+\tau\) for the sixteen internal tracks of Appendix~B. For \(h+\mathcal{R}\) cells the extension below a station-tree leaf takes only \(\mathcal{R}\) more indices. A block of \(2^{\mathcal{R}}-1\) indices accommodates this list including its root. At each block root assign separate interface tracks to the accumulator of width \(\mathcal{R}+1\), the local address of width \(\mathcal{R}\), the output port, distribution channel, flag and result. The global root uses the internal tracks for storage and the target as in Appendix~B. Keep all live history and interface data in place during the query, except for the reversible address movements and result updates. Hence Appendix~B charges only the local word accesses at the block boundaries at the higher per-tick cost. History shifts, even across the joins, still cost constant depth.

\textbf{One clean word.} Put one input at every index above the groups, using \(2^{\mathcal{H}}-1=o(n)\) inputs. Divide the rest evenly, up to rounding, among the groups. The total number of tag-0 sites is \(2^{L+1}-1\). Each group receives \(\Theta(2^{\mathcal{R}_{\mathrm{group}}})\) inputs. Choose its root and both reserves first, then fill in breadth-first order. In its left and right child subtrees respectively take lists of \(s+1\) indices for the first and second reserves, where \(s=L+1\) or \(m\) is the leaf width. The first \(s\) sites hold a word, the last a flag. Both lists fit since \(s=O(m)\) and the smaller group scale is quadratic in \(m\). This choice exercises all three batches.

Use root lists in each group for the helper word and spare of Appendix~C. All sites in these lists and both reserves lie within \(O(\log m)=O(\mathcal{R}_{\mathrm{group}})\) edges of the group root. A connected region of \(O(m)\) sites contains these lists and both reserves. Both summation circuits use the second word as the physical leaf port. In the middle batch we swap the words immediately before and after each call to the sum or its inverse (Appendix~D). Local counting therefore reads the inputs at their original sites. The group root is outside both reserves. Upper exchanges use only tag 0, while the internal station words use other tags. Thus even the stored internal addends of the segmented sum are unchanged between its two calls.

At internal stations use the long tracks for the word and padding of Lemma~3 or for both rails of Lemma~4. For the latter, include the two sentinels in length \(m+2\). Every tail needs at most \(m+2\) additional indices. At a leaf use interface lists for padding or the two rails with the control word on the outgoing rail. At the global root use separate lists for \(W\) and \(T\). For the segmented sum connect the root word and \(W\) at their heads. For the broadcast swap \(W\) into the source positions and back. Both transfers involve \(O(m)\) sites, and the rail and word tracks support the bounded-distance operations of Appendix~F. In a cut of length \(\lambda\), only the word and padding prefixes of length at most \(\lambda\) at each of three heads are needed. Their auxiliary paths are disjoint across parents of one parity, irrespective of the positions of their tails.

\textbf{Inside a Fourier group.} At the group root place a perfect column tree of height \(\lceil\log_2 n_{\mathrm{col}}\rceil\), taking its first \(n_{\mathrm{col}}\) leaves in order. Under each such leaf use a perfect tree of height \(a=\lceil\log_2 m\rceil\) for the rows. Its root is the column head. Use this same tree for the column station sum. Put its internal word and padding on long tracks of length \(2\ell_{\mathrm{col}}+1\), using prefixes for shorter calls. Below each row leaf provide a list of \(2\ell_{\mathrm{col}}+2\) vertices. This suffices even for an entire internal track extension with the join included. The maximum required depth below the group root is at most

\begin{equation}\begin{aligned}&\lceil\log_2 n_{\mathrm{col}}\rceil+a+\lfloor\log_2(2\ell_{\mathrm{col}}+2)\rfloor\\&\quad=2\log_2 m+O(1)\le\mathcal{R}_{\mathrm{group}}-1.\end{aligned}\end{equation}
At each row leaf assign parallel lists for the station word, its padding, the fragment, a helper fragment for the controlled increment and a spare. Keep a private control slot at the head and four further slots for boundary operands (the two bits of a pair on each side suffice). Unused rows still have station words. During a column call the first two lists and the fragment support the leaf addition and its inverse. During a row sweep each batch visits separate slots. At a boundary use the heads of the two participating fragments, finishing the local work before the crossing and returning all operands before advancing the control. Thus a transfer in Appendix~F connects only a constant number of head sites per row.

At each column head take separate lists of length \(2\ell_{\mathrm{col}}+2\) for the digit, increment helper and zero-test ladder. Also provide single slots for \(C_i,E_i,e,d\) and a spare. Use \(e,d\) at the first active column of a merge, reusing them only after the merge returns. The guard is part of the digit. Only the selected guard bits move to the comparison slots. The values displaced into the guard are outside the shortened top subtraction. Thus the inverse placements of Appendix~E restore these values even on a nonzero guard. The helper and ladder have separate storage. The high increment uses its own helper tracks.

For a merge, attach each digit list to its own column head. These paths and the column tree give exactly the interval connections of Appendix~F. Swap the active suffix of the leaf word into the digit tracks in one permutation. The displaced data wait at the port. No merge needs that port once the digits have been distributed. The port is reassembled before changing parity. For a row sweep, use only the column tree, the row trees and the private slots for the transfers between heads. Loading the controls into the first column of a sweep and returning them uses the full row tree of that column and the path to the control rail. This takes \(O(m)\) sites. Distributing digits uses \(O(n_{\mathrm{col}}\ell_{\mathrm{col}}+m)=O(m)\) sites. Since control loading and digit distribution occur at different times, the same layout supports both schedules. The layer simulation includes the waits and return paths charged in Appendix~F.

\textbf{Query and return.} Read the channel and switch addresses of Appendix~D as indices from the block or global root, then append their query tags. The two rails, bus position and spare use the same range with distinct tags as needed. The bus occupies the last forward position. Start the rails at the root by the short-list rule. The first switch has index depth six. Two neighboring query levels differ by a bounded distance, so the rail head and all consecutive routing steps have bounded connections. The address and rails together need a connected region of \(O(m)\) sites globally or \(O(\mathcal{R})\) in a block. Leave selectors and the output outside the route permutation. A controlled output update can reach all these operands within the same region. After the pair of queries and unloading, all query sites have returned, so the original schedule can run backward. This proves Lemma~5.

\RaggedRight
\bibliography{refs}
\end{document}

%% file: byline.tex
\author{Chengzhuo~Xu}
\affiliation{School of Computer Science and Engineering, Southeast University, Nanjing 211189, China}
\author{Xiao~Chen}
\affiliation{College of Information Engineering, China Jiliang University, Hangzhou 310018, China}
\author{Zhihao~Liu}
\email[Corresponding author: ]{liuzhtopic@163.com}
\affiliation{School of Computer Science and Engineering, Southeast University, Nanjing 211189, China}
\affiliation{Key Laboratory of Computer Network and Information Integration (Southeast University), Ministry of Education, Nanjing 211189, Jiangsu, China}
\newcommand{\AdditionalStatements}{}
\newcommand{\DisclosureDetails}{}